\documentclass[aps,prx,10pt,twocolumn,superscriptaddress,nofootinbib,floatfix]{revtex4-2}

\usepackage{amsmath,amssymb,amsthm,bm,mathtools}
\usepackage{graphicx}
\usepackage[dvipsnames]{xcolor}
\usepackage[colorlinks=true,linkcolor=NavyBlue,citecolor=NavyBlue,urlcolor=NavyBlue]{hyperref}

\newtheorem{theorem}{Theorem}
\newtheorem{proposition}{Proposition}
\newtheorem{lemma}{Lemma}

\newcommand{\ket}[1]{|#1\rangle}
\newcommand{\bra}[1]{\langle #1|}
\newcommand{\braket}[1]{\langle #1\rangle}
\newcommand{\prj}[1]{|#1\rangle\langle #1|}
\newcommand{\Tr}{\operatorname{Tr}}
\newcommand{\id}{\mathbb{I}}
\newcommand{\E}{\mathbb{E}}
\newcommand{\ZA}{\mathcal{Z}_A}
\begin{document}

\title{Finite-Key Side-Channel-Secure Quantum Key Distribution with Asymptotically Optimal Privacy Entropy}

\author{Cong Jiang}
\affiliation{Jinan Institute of Quantum Technology and Jinan branch, Hefei National Laboratory, Jinan, Shandong 250101, China}

\author{Xiang-Bin Wang}
\affiliation{Jinan Institute of Quantum Technology and Jinan branch, Hefei National Laboratory, Jinan, Shandong 250101, China}
\affiliation{State Key Laboratory of Low Dimensional Quantum Physics, Department of Physics, Tsinghua University, and Frontier Science Center for Quantum Information, Beijing 100084, China}
\affiliation{International Quantum Academy, Shenzhen 518048, China}

\begin{abstract}
We propose a unified side-channel-secure quantum key distribution protocol with asymptotically optimal privacy entropy (AOPE-SCS). The protocol supports two encoding methods, intensity coding (IC) and phase coding (PC). A single proof establishes composable finite-key security for both methods against arbitrary coherent attacks. Using a common two-state virtual-source model, we combine complex operator interpolation with continuous binomial spectral filtering to preserve coherence between the error-free and bit-error subspaces. Both methods use all retained rounds for key generation without random test sampling. We compare finite-key rates with Gram benchmarks at matched one-way reconciliation cost. In simulations with $10^{12}$ pulse pairs and $4\%$ misalignment, both methods achieve more than $99\%$ of their respective asymptotic Gram-matrix limits at $100$~km. At this distance, the IC and PC methods achieve $2.05$ and $4.41$ times the key rates of the corresponding earlier protocols, respectively. The maximum distance for a positive key increases by $36$~km for IC and $47$~km for PC. PC gives higher rates at low misalignment, while IC tolerates larger phase errors.
\end{abstract}

\maketitle

\section{Introduction}
\label{sec:intro}

Quantum key distribution (QKD)~\cite{bb84,xu2020,pirandola2020} offers information-theoretic key agreement governed by quantum mechanics, yet real implementations confront physical device imperfections that deviate from idealized security models~\cite{gllp}. Decoy-state methods~\cite{hwang2003,wang2005,lo2005} defeat photon-number-splitting attacks on weak coherent pulses, and measurement-device-independent QKD (MDI-QKD)~\cite{mdi2012} closes all detector side channels at an untrusted relay, leaving transmitter imperfections as a major security challenge. High-speed electro-optic modulators exhibit state-dependent intensity fluctuations, pulse-shape and spectral distortions, errors in the applied phase, and polarization-mode coupling~\cite{tamaki2014,wang2018njp,pereira2019}. Accurately characterizing multi-mode source flaws across every optical degree of freedom is experimentally demanding.

Side-channel-secure QKD (SCS-QKD)~\cite{scs,zhang2022prl,jiang2023,jiang2024prr,jiang2025oe} addresses this transmitter bottleneck by certifying source security from whole-space vacuum-projection lower bounds. As established in Ref.~\cite{jiang2024prr}, under independent round-wise state preparation, any two-state protocol whose emitted states across all outgoing optical and passive side-channel modes obey certified vacuum-probability lower bounds can be generated from an ideal pure two-state virtual source by setting-independent local quantum channels, without requiring decoy states, phase randomization, or photon-number distributions. In this work, we assume independent state preparation across rounds and do not consider Trojan-horse attacks or pattern effects. Extensions to these cases have been studied in Ref.~\cite{jiang2025oe}. In intensity-coding SCS (IC-SCS)~\cite{scs,jiang2023,jiang}, Alice and Bob each randomly send a coherent pulse or a near-vacuum pulse to Charlie, an untrusted interferometric relay. Dark-port clicks generate the raw key, and destructive interference between two signal pulses suppresses bit errors. Shan \emph{et al.}~\cite{shan} introduced phase-coding to perform SCS (PC-SCS). Both users choose phases from $\{0,\pi\}$ for weak pulses of equal intensity and retain clicks from both interference ports. Because every pulse pair carries signal intensity, phase coding achieves higher click utilization at small interferometric misalignment $E_d$, whereas at larger $E_d$ its raw bit-error rate satisfies $E_{\mathrm{bit}}\ge E_d$ and degrades rapidly compared with intensity coding.

Despite its minimal source assumptions, finite-key SCS-QKD against general coherent attacks has remained well below its asymptotic potential. Three factors limit the finite-key performance of IC-SCS~\cite{jiang} and \mbox{PC-SCS}~\cite{shan}.
\begin{enumerate}
\item \emph{Cross-sector decoherence from untagged-bit pinching and test sampling.} Inspired by IC-SCS, where error-free positions carry the raw key signal while bit-error events constrain eavesdropping, one can eliminate random test sampling by retaining all single-click rounds in a single reconciliation pass and counting bit errors after syndrome verification. However, conventional phase-error proofs either sacrifice a random test sample to bound a global Bell projector~\cite{shan} or introduce a virtual per-position correctness flag $F_{\mathrm{sec}}$ that projects each round onto either the correct subspace $\mathcal{S}_C$ or the bit-error subspace $\mathcal{S}_E$~\cite{jiang}. Introducing a per-position flag reveals the error pattern $F_{\mathrm{sec}}$ to Eve in the security proof ($H(A|E,F_{\mathrm{sec}})\le H(A|E)$) and erases the off-diagonal quantum coherence between $\mathcal{S}_C$ and $\mathcal{S}_E$.
\item \emph{Cascaded finite-size concentration and dimension penalties.} Earlier SCS proofs chain multiple Chernoff, Kato, and Azuma inequalities~\cite{kato2020,jiang,shan} alongside smooth-min-entropy uncertainty relations with $O(\sqrt{\varepsilon_{\mathrm{ph}}})$ privacy-amplification overheads~\cite{tr,tomamichel2012,lh,vl}, while de Finetti or operator-pinching reductions~\cite{ogawa2004,hayashi2002,christandl2009,shan2025} pay polynomial dimension penalties scaling as $2\log_2\binom{L+3}{3}$.
\item \emph{Absence of a matched collective-attack upper benchmark.} Without a collective-attack conditional-entropy upper bound matched to the whole-space vacuum-bounded source model, it remained unclear how close any one-pass SCS security proof comes to the asymptotic privacy-entropy limit.
\end{enumerate}

We introduce AOPE-SCS, a one-pass SCS-QKD protocol with two encoding methods, intensity coding (IC) and phase coding (PC). The name AOPE refers to the asymptotically optimal privacy entropy established under the conditions of Theorem~\ref{thm:opt}. The IC and PC methods differ in state preparation, click selection, and bit labeling, but share a single composable security proof. After one round of error correction and verification, Bob uses all retained events to determine the secret key length. The proof bounds the privacy entropy of Alice's entire $L$-bit raw key while preserving quantum coherence between the error-free and bit-error subspaces.

On the finite-key side (Theorem~\ref{thm:finite}), pulling the retained block test operator back to emission coordinates yields whole-block binomial domination against arbitrary coherent attacks. Applying Hirschman's three-lines complex interpolation~\cite{hirschman1952,sutter2017} at the vector level constructs a global positive operator witness that avoids polynomial pinching penalties. Combining this witness with a non-commuting logistic binomial inversion, a continuous spectral filter, net-length-only public announcement, and variable-length Hermitian cross-term Toeplitz hashing~\cite{rt,trt} yields linear $\varepsilon_{\mathrm{ph}}$ scaling and single-pass composability.

On the asymptotic side (Proposition~\ref{prop:gram} and Theorems~\ref{thm:rank1}--\ref{thm:opt}), we formulate the collective-attack conditional-entropy minimization over $4\times 4$ virtual-source Gram decompositions~\cite{winick2018,primaatmaja2019,wang2019npj} and prove the corresponding operational converse via the quantum asymptotic equipartition property~\cite{tcr2009,tomamichel2016}. Under Slater strict interior feasibility, we prove via complementary slackness and Ky Fan's eigenvalue inequality~\cite{kyfan1949} that whenever the per-round retained click probability $q$ satisfies $q<\gamma_1+\gamma_2$ (where $\gamma_1\le\gamma_2$ are the two smallest eigenvalues of the prior-weighted virtual-source Gram matrix $G$), an optimal dual source-constraint multiplier of rank at most one exists. Using Lieb's trace concavity theorem~\cite{lieb1973,tropp2012} and log-barrier regularization, we show that as the block size $N\to\infty$, our coherent-attack rank-1 finite-key bound converges to the collective-attack conditional entropy $H_*$.

We compare the IC and PC methods of AOPE-SCS with IC-SCS~\cite{jiang} and PC-SCS~\cite{shan}, respectively. For each method we also quantify the gap to the asymptotic Gram-matrix limit and examine how interferometer alignment affects the choice of method.

Section~\ref{sec:framework} presents the source model and the AOPE-SCS protocol. Sections~\ref{sec:finite} and~\ref{sec:gram} establish the finite-key bound and its conditional asymptotic optimality. Section~\ref{sec:numerics} examines transmission distance, block size, and phase misalignment. Section~\ref{sec:conclusion} concludes the paper. Appendices~\ref{app:source}--\ref{app:gram} contain the proofs.

\section{AOPE-SCS Protocol and Two-State Virtual Source}
\label{sec:framework}

\subsection{Whole-Space Vacuum Reduction for Practical Two-State Sources}
\label{sec:source}

Consider a two-party interferometric QKD session consisting of $N$ rounds. In each round $m\in\{1,\dots,N\}$, Alice ($r=A$) and Bob ($r=B$) independently choose classical bit labels $i_m\in\{0,1\}$ and $j_m\in\{0,1\}$ with pre-assigned probabilities $\Pr_A(1)=p_A$, $\Pr_A(0)=1-p_A$ and $\Pr_B(1)=p_B$, $\Pr_B(0)=1-p_B$. Conditioned on the current setting $k\in\{0,1\}$, sender $r$ independently prepares a possibly mixed multimode quantum state $\sigma_{r,k}^{(m)}$ on all outgoing optical signal modes and passive transmitter side-channel modes.

Following the two-state reduction theorem of Ref.~\cite{jiang2024prr}, no assumption is placed on the Hilbert-space dimension, photon-number statistics, spectral-temporal profile, or phase coherence of $\sigma_{r,k}^{(m)}$ beyond a whole-space vacuum-projection lower bound:
\begin{equation}
\Tr\!\big(\sigma_{r,k}^{(m)}\prj{\mathrm{vac}}_{\mathrm{all}}\big) \ge v_{rk},
\qquad r\in\{A,B\},\ k\in\{0,1\},
\label{eq:vac_bound}
\end{equation}
where $\ket{\mathrm{vac}}_{\mathrm{all}}$ is the joint vacuum across every mode leaving transmitter $r$ and $v_{r0},v_{r1}\in(0,1]$ satisfy $v_{r0}+v_{r1}>1$. Define the worst-case pure-state overlap
\begin{equation}
g_r = \sqrt{v_{r0}v_{r1}} - \sqrt{(1-v_{r0})(1-v_{r1})} > 0.
\label{eq:gr}
\end{equation}

\begin{proposition}[Two-state virtual-source reduction~\cite{jiang2024prr}]
\label{prop:source}
Suppose each round is prepared independently and obeys Eq.~\eqref{eq:vac_bound} with $v_{r0}+v_{r1}>1$. Then there exist pure virtual states $\{\ket{\varphi_{r0}},\ket{\varphi_{r1}}\}$ with real inner product $\braket{\varphi_{r0}|\varphi_{r1}}=g_r$ and setting-independent local round-wise completely positive trace-preserving (CPTP) maps $\mathcal{E}_A^{(m)}\otimes\mathcal{E}_B^{(m)}$ (implementable by Eve via local isometries and ancilla trace-out) satisfying $\mathcal{E}_r^{(m)}(\prj{\varphi_{rk}})=\sigma_{r,k}^{(m)}$ for $k\in\{0,1\}$. Consequently, in the entanglement-based picture, each round prepares an identical two-qubit virtual-source marginal on the shielded label registers $A_{0,m}B_{0,m}$ with prior-weighted Gram matrix
\begin{align}
G &= G_A \otimes G_B, \nonumber\\
G_r &= \begin{pmatrix} 1-p_r & g_r\sqrt{p_r(1-p_r)} \\ g_r\sqrt{p_r(1-p_r)} & p_r \end{pmatrix},
\label{eq:Gram_source}
\end{align}
ordered in the two-party label basis $\{\ket{00},\ket{01},\ket{10},\ket{11}\}$, and $G^{\otimes N}$ fixes the $N$-round virtual-source label marginal $\rho_{A_0^N B_0^N}$ against arbitrary coherent attacks.
\end{proposition}

Appendix~\ref{app:source} proves Proposition~\ref{prop:source}. Throughout this paper, the intensity $\mu_{rk}$ denotes an upper bound on the mean photon number over all outgoing modes of sender $r$ at setting $k$. For Poissonian photon statistics, the corresponding vacuum-probability lower bound is $v_{rk}=e^{-\mu_{rk}}$~\cite{jiang2023,jiang2024prr,jiang}.

\subsection{One-Pass Protocol with Two Encoding Methods}
\label{sec:protocol}

AOPE-SCS proceeds in four stages. The IC and PC methods use the same postprocessing without random test sampling. Table~\ref{tab:encodings} summarizes the differences between them.
\begin{table}[t]
\caption{The two encoding methods of AOPE-SCS. IC labels refer to the emission settings. PC labels refer to the bits after Bob's port-dependent flip.}
\label{tab:encodings}
\begin{ruledtabular}
\begin{tabular}{lcc}
Feature & IC method & PC method \\
\colrule
Priors $(p_A,p_B)$ & Optimized & $(1/2,\,1/2)$ \\
Vacuum bounds & $e^{-\mu_0},\,e^{-\mu_r}$ & $e^{-\mu},\,e^{-\mu}$ \\
Retained clicks & Port ``$-$'' & Ports ``$\pm$'' \\
Sector $\mathcal{S}_C$ & $\{\ket{01},\ket{10}\}$ & $\{\ket{00},\ket{11}\}$ \\
Sector $\mathcal{S}_E$ & $\{\ket{00},\ket{11}\}$ & $\{\ket{01},\ket{10}\}$ \\
Error count $M$ & $n_{00}+n_{11}$ & $n_{01}+n_{10}$ \\
Rank-1 test $P$ & $\prj{v(\bm{\theta})}$ & $\prj{--}$ \\
\end{tabular}
\end{ruledtabular}
\end{table}

\begin{enumerate}
\item \emph{State preparation and interferometric announcement.} Over $N$ pulse pairs, Alice and Bob prepare their two-state signals independently with probabilities $(1-p_r,p_r)$.
\begin{itemize}
\item \textbf{IC method.} Setting $0$ selects a near-vacuum pulse and setting $1$ a phase-stabilized signal pulse. The intensity bounds are $\mu_{r0}=\mu_0$ and $\mu_{r1}=\mu_r$. Alice and Bob may choose different values of $\mu_r$ and $p_r$. At the central beam splitter, Charlie's reference frame routes constructive interference of equal-amplitude pulses toward bright port ``$+$'' and destructive interference toward dark port ``$-$''. Only rounds where Charlie announces a single click in dark port ``$-$'' are retained, and Bob flips his classical bit ($j_m\mapsto 1-j_m$) to form his raw key. We index the counts by the emission settings $(i,j)\in\{0,1\}^2$. Single-pulse emissions $(0,1)$ and $(1,0)$ constitute the error-free key pairs, whereas vacuum and double-pulse emissions $(0,0)$ and $(1,1)$ constitute the bit-error pairs ($M=n_{00}+n_{11}$).
\item \textbf{PC method.} Alice and Bob choose phases $0$ and $\pi$ with equal probabilities $p_A=p_B=1/2$. Both phase settings share the same intensity bound $\mu$, so $v_{r0}=v_{r1}=e^{-\mu}$ and $g_r=2e^{-\mu}-1$. All rounds in which Charlie announces a single click in either port $c\in\{+,-\}$ are retained. Bob keeps his bit on port ``$+$'' and flips his bit ($b\mapsto 1-b$) on port ``$-$'', aligning constructive interference into error-free bit pairs $(0,0)$ and $(1,1)$ on both ports.
\end{itemize}
Let $\boldsymbol{\xi}$ denote Charlie's public announcement record across all $N$ rounds, and let $L=|\mathcal{K}(\boldsymbol{\xi})|$ be the number of retained rounds. If $L=0$, the session aborts.
\item \emph{One-way error correction and single-pass verification.} Abort if the pre-agreed syndrome length $\lambda_{\mathrm{EC}}\ge L$. Alice sends the syndrome of her retained string $\mathbf A=(A_1,\ldots,A_L)$ over the authenticated public channel used throughout. Bob decodes $\hat{\mathbf A}$ from the syndrome, his raw string, and $\boldsymbol\xi$. Encoding and decoding are deterministic for fixed settings. Alice then draws a uniform seed $R_{\mathrm{ver}}$ independent of all prior data and quantum systems given $L$. It selects a universal$_2$ hash $v$ with $\ell_{\mathrm{ver}}$ output bits (40 in our simulations). Alice sends $R_{\mathrm{ver}}$ and $v(\mathbf A)$. Bob aborts if $v(\hat{\mathbf A})\ne v(\mathbf A)$. Thus $\Pr(\hat{\mathbf A}\ne\mathbf A\ \text{and verification passes})\le\varepsilon_{\mathrm{cor}}=2^{-\ell_{\mathrm{ver}}}$.
\item \emph{Post-verification joint-count scoring and net-length announcement.} After verification succeeds, Bob evaluates the realized joint-label counts $\mathbf{n}=(n_{00},n_{01},n_{10},n_{11})$ ($\sum_{i,j}n_{ij}=L$, total bit errors $M$) by comparing $\hat{\mathbf{A}}$ against his own retained labels, computes the block log-score $T_{\mathrm{sc}}=\sum_{i,j}n_{ij}f_{ij}$ using offline-fixed real weights $\{f_{ij}\}$, determines the variable output key length $\ell\in\{0,1,\dots,L\}$ via Eq.~\eqref{eq:key_length}, and publicly announces only the net integer length $\ell$.
\item \emph{Privacy amplification.} For $\ell>0$, Alice draws a fresh public seed $R_{\mathrm{PA}}$ that, given $L$, is uniform and independent of $R_{\mathrm{ver}}$ and all prior data and quantum systems. It selects a binary $L\times L$ Toeplitz matrix~\cite{krawczyk1994}. Alice and Bob apply its first $\ell$ rows to obtain $K_A=\mathsf{Hash}(\mathbf{A})$ and $K_B=\mathsf{Hash}(\hat{\mathbf{A}})$.
\end{enumerate}

We adopt the standard composable variable-length security criterion~\cite{vl}. Let $\rho_{K_A K_B \Omega E}$ be the subnormalized state on $\ell>0$, with $\Tr\rho=\Pr(\ell>0)$. The public record $\Omega$ consists of $\boldsymbol\xi$, the syndrome, the verification tag, both public seeds and $\ell$. Let $\Pi_\ell$ project onto length $\ell$ in $\Omega$, and let $\rho^{\mathrm{ideal}}_{K_A K_B \Omega E}=\sum_{\ell>0}2^{-\ell}(\sum_{k\in\{0,1\}^\ell}\prj{k,k}_{K_A K_B})\otimes\Tr_{K_A K_B}(\Pi_\ell\rho_{K_A K_B\Omega E}\Pi_\ell)$. The protocol is $\varepsilon_{\mathrm{joint}}$-secure if the trace distance $\Delta(\rho,\sigma)=\frac{1}{2}\|\rho-\sigma\|_1$ satisfies
\begin{equation}
\Delta\big(\rho_{K_A K_B \Omega E},\,\rho^{\mathrm{ideal}}_{K_A K_B \Omega E}\big) \le \varepsilon_{\mathrm{joint}}.
\label{eq:sec_def}
\end{equation}

\subsection{Physical Role of Cross-Sector Quantum Coherence}
\label{sec:coherence}

Before stating our finite-key and asymptotic theorems, a two-qubit decomposition illustrates why avoiding per-position correctness flags improves upon prior SCS security proofs~\cite{jiang,shan}. Consider the PC method in Bob's post-flip coordinates (Table~\ref{tab:encodings}), where error-free positions span $\mathcal{S}_C=\operatorname{span}\{\ket{00},\ket{11}\}$ and bit-error positions span $\mathcal{S}_E=\operatorname{span}\{\ket{01},\ket{10}\}$. Because $(\id_A\otimes X_B)\ket{--}=-\ket{--}$, Bob's unitary bit flip on port ``$-$'' leaves $\ket{--}=\ket{-}_A\otimes\ket{-}_B$ invariant up to a global sign. On the virtual source (Proposition~\ref{prop:source}) with $p_A=p_B=1/2$ and $g_A=g_B=2e^{-\mu}-1$, $\ket{-}=(\ket{0}-\ket{1})/\sqrt{2}$ is an eigenvector of $G_r$ with eigenvalue $(1-g_r)/2=1-e^{-\mu}\approx \mu$, so the virtual source places small weight
\begin{equation}
Q = \bra{--}G\ket{--} = \big(1-e^{-\mu}\big)^2 \approx \mu^2
\label{eq:Q_pc}
\end{equation}
on the rank-1 test projector $P=\prj{--}$.

Expressing $\ket{--}$ in the Bell basis $\{\ket{\Phi^\pm}=(\ket{00}\pm\ket{11})/\sqrt{2},\,\ket{\Psi^\pm}=(\ket{01}\pm\ket{10})/\sqrt{2}\}$ gives
\begin{equation}
\ket{--} = \frac{\ket{\Phi^+} - \ket{\Psi^+}}{\sqrt{2}},
\qquad \ket{\Phi^+}\in\mathcal{S}_C,\quad \ket{\Psi^+}\in\mathcal{S}_E.
\label{eq:bell_split}
\end{equation}
Let $T_\pm$ be the subnormalized PC label states before Bob's flip. By completeness, $T_++T_-\preceq G$. For $q=\Tr(T_++T_-)>0$, the retained state averaged over both ports is $\tau=(T_++VT_-V^\dagger)/q$, where $V=\id_A\otimes X_B$. Since $V^\dagger P V=P$, $q\Tr(\tau P)\le Q$. In the Bell basis,
\begin{equation}
\Tr(\tau P) = \frac{1}{2}\Big(\tau_{\Phi^+\Phi^+} + \tau_{\Psi^+\Psi^+} - 2\operatorname{Re}\tau_{\Phi^+\Psi^+}\Big),
\label{eq:coherence_term}
\end{equation}
where $x=\tau_{\Phi^+\Phi^+}$ and $y=\tau_{\Psi^+\Psi^+}$ are the two populations. Let $\Pi_C,\Pi_E$ project onto $\mathcal S_C,\mathcal S_E$, respectively. Cauchy--Schwarz gives $|\tau_{\Phi^+\Psi^+}|\le\sqrt{xy}$. Hence $(\sqrt{x}-\sqrt{y})^2\le 2\Tr(\tau P)\le 2Q/q$. Since $y\le\Tr(\Pi_E\tau)=E_{\mathrm{bit}}$ for this ensemble, $x\le(\sqrt{E_{\mathrm{bit}}}+\sqrt{2Q/q})^2$.

When Eve holds a purification of $\tau$, $H(A|E)=S_{\mathrm{vN}}(\ZA(\tau))-S_{\mathrm{vN}}(\tau)$ after Alice's $Z$ measurement. This difference bounds $H(A|E)$ from below for any extension of $\tau$. Revealing the per-position correctness flag $F_{\mathrm{sec}}\in\{C,E\}$ gives $H(A|E,F_{\mathrm{sec}})\le H(A|E)$. Pinching the state into the two sectors removes the cross term in Eq.~\eqref{eq:coherence_term}. Pinching $P$ itself ($\Pi_C P\Pi_C+\Pi_E P\Pi_E=\frac{1}{2}\prj{\Phi^+}+\frac{1}{2}\prj{\Psi^+}$) destroys the virtual-source cancellation ($\Tr[G(\Pi_C P\Pi_C+\Pi_E P\Pi_E)]\approx 1/2$ instead of $Q\approx \mu^2$).

The same mechanism operates in the IC method, where $\mathcal{S}_C=\operatorname{span}\{\ket{01},\ket{10}\}$ carries single-pulse signal clicks and $\mathcal{S}_E=\operatorname{span}\{\ket{00},\ket{11}\}$ carries vacuum and double-pulse bit-error clicks. Theorem~\ref{thm:finite} allows any normalized IC test vector with $0<Q<1$. In the IC simulations we parameterize $\ket{v}=\ket{\widetilde{v}(\bm{\theta})}/\|\ket{\widetilde{v}(\bm{\theta})}\|$ using the three-parameter real tilt ansatz
\begin{align}
\ket{\widetilde{v}}(\bm{\theta})
&= \sum_{i,j\in\{0,1\}} (-1)^{i+j}\sqrt{\pi_{1-i,1-j}}\,\Big[1 + (-1)^{i+j}\theta_0 b_A b_B \nonumber\\
&\qquad\qquad + (-1)^i\theta_1 b_A + (-1)^j\theta_2 b_B\Big]\ket{ij},
\label{eq:ic_v}
\end{align}
with $\pi_{ij}=\Pr_A(i)\Pr_B(j)$ and $b_r=\sqrt{(1-g_r)/(1+g_r)}$. The untilted vector couples the sectors with opposite signs. For any tilt, the exact weight is
\[
 Q=\frac{1+\|\bm{\theta}\|^2}{\|\widetilde v\|^2}
 \prod_{r=A,B}\big[2p_r(1-p_r)(1-g_r)\big].
\]
Indeed, $(\sqrt{p_r},\pm\sqrt{1-p_r})^{\mathsf T}$ are orthogonal in the $G_r$ form. For bounded tilt and Poissonian bounds with $\mu_0\ll\mu_r\ll1$ and $p_r\ll1$, $Q$ scales as $p_Ap_B\mu_A\mu_B$.

\section{Finite-Key Security via Complex Interpolation and Binomial Spectral Filtering}
\label{sec:finite}

We derive a single finite-key bound for both methods of AOPE-SCS against arbitrary coherent attacks. Let $\ZA(\cdot)=\sum_{a\in\{0,1\}}(\prj{a}_A\otimes\id_B)(\cdot)(\prj{a}_A\otimes\id_B)$ denote the Alice-only $Z$-basis pinching map on $\mathbb{C}^2_A\otimes\mathbb{C}^2_B$, which erases coherence between $a=0$ and $a=1$ while preserving internal Bob coherence within each Alice block. On $L$ retained rounds, $\mathcal{Z}_{A^L}=\ZA^{\otimes L}$ pinches Alice's $L$-bit computational basis $\ket{\mathbf{a}}_{A^L}$.

Fix offline before the session:
\begin{itemize}
\item a rank-one projector $P_{\mathrm{src}}=\prj{v}$ with $Q=\Tr(GP_{\mathrm{src}})\in(0,1)$. IC uses emission coordinates, with any unit vector $\ket{v}$ (Eq.~\eqref{eq:ic_v} in simulations). PC uses $\ket{v}=\ket{--}$, whose projector is invariant under $\id_A\otimes X_B$. Thus in both methods the retained test is $P=P_{\mathrm{src}}$,
\item an interpolation exponent $t\in(0,1]$, a test slope $h>0$, and $u=th$;
\item a strictly positive Alice-pinched $4\times 4$ reference matrix $S=\ZA(S)=S_0\oplus S_1\succ 0$ parameterized on each $2\times 2$ Alice block $a\in\{0,1\}$ by nominal positive design frequencies $\bar{p}_{a0},\bar{p}_{a1}$ ($\sum_{a,b}\bar{p}_{ab}=1$) and correlation coefficient $r_a\in(-1,1)$ as
\begin{equation}
S_a = \begin{pmatrix} \bar{p}_{a0} & r_a\sqrt{\bar{p}_{a0}\bar{p}_{a1}} \\ r_a\sqrt{\bar{p}_{a0}\bar{p}_{a1}} & \bar{p}_{a1} \end{pmatrix},
\label{eq:S_param}
\end{equation}
together with a real diagonal score matrix $F=\operatorname{diag}(f_{00},f_{01},f_{10},f_{11})$ ($D=e^F$) and a constant $\kappa\ge 1$ satisfying the single-round operator inequality
\begin{equation}
\ZA(R_t) \preceq \kappa S, \qquad
R_t = \Big(S^{t/2} D^{t/2} e^{-u P} D^{t/2} S^{t/2}\Big)^{1/t};
\label{eq:single_round}
\end{equation}
\item a threshold $z\in\mathbb{R}$ and mixing parameter $\lambda\in(0,1]$ satisfying the discrete binomial tail inequality
\begin{equation}
\sum_{j=0}^{N} \binom{N}{j} Q^j (1-Q)^{N-j} \frac{1}{1-\lambda + \lambda e^{u(z-j)}} \le \varepsilon_{\mathrm{ph}};
\label{eq:binom_tail}
\end{equation}
\item error-correction syndrome length $\lambda_{\mathrm{EC}}$, verification tag length $\ell_{\mathrm{ver}}$, privacy-amplification parameter $\varepsilon_{\mathrm{pa}}>0$, and a rule for the positive-length cardinality cap $d=d(L)$. For $L>0$, take the smallest positive integer $d<L$ satisfying
\begin{equation}
A_{\max} - \log_2 d < 1 + d\,\delta_{\mathrm{step}},
\label{eq:d_cap}
\end{equation}
or set $d=L$ if none qualifies. The maximum uncharged block budget is
\begin{equation}
A_{\max} = \frac{L(\max_{i,j}f_{ij}-\ln\kappa)-h z}{\ln 2} + B_t - \lambda_{\mathrm{EC}} - \ell_{\mathrm{ver}} - C_{\mathrm{PA}},
\label{eq:A_max}
\end{equation}
where $\delta_{\mathrm{step}}=\max\{1,\,|f_C-f_E|/\ln 2\}$ for symmetric PC scores ($f_{00}=f_{11}=f_C$, $f_{01}=f_{10}=f_E$). For IC and all other PC scores, set $\delta_{\mathrm{step}}=1$.
\end{itemize}

Define the continuous-filter bonus $B_t$ and privacy-amplification constant $C_{\mathrm{PA}}$ (both in bits):
\begin{equation}
B_t = \frac{\ln(1+t)+\ln(1+2t)}{t\ln 2}, \qquad
C_{\mathrm{PA}} = 2\log_2\frac{1+\sqrt{\varepsilon_{\mathrm{ph}}}}{2\varepsilon_{\mathrm{pa}}},
\label{eq:Bt_CPA}
\end{equation}
noting that $\lim_{t\downarrow 0} B_t = 3/\ln 2 \approx 4.328$~bits, and for realized joint counts $\mathbf{n}=(n_{00},n_{01},n_{10},n_{11})$ with total score $T_{\mathrm{sc}}=\sum_{i,j}n_{ij}f_{ij}$, define the block privacy entropy
\begin{equation}
H_{\mathrm{priv}}(T_{\mathrm{sc}},L) = \frac{T_{\mathrm{sc}} - h z - L\ln\kappa}{\ln 2} + B_t.
\label{eq:H_priv}
\end{equation}

\begin{theorem}[Finite-key security of AOPE-SCS against coherent attacks]
\label{thm:finite}
Suppose the emitters satisfy Proposition~\ref{prop:source} and the offline parameters specified above satisfy Eqs.~\eqref{eq:single_round}--\eqref{eq:A_max}. If on an accepted block of $L>0$ retained rounds ($\lambda_{\mathrm{EC}}<L$) Alice and Bob extract a secret key via linear binary Toeplitz hashing of variable net length
\begin{align}
\ell = \min\!\Big\{L,\ \max\!\big\{0,\ \big\lfloor &H_{\mathrm{priv}}(T_{\mathrm{sc}},L) - \lambda_{\mathrm{EC}} \nonumber\\
&- \ell_{\mathrm{ver}} - C_{\mathrm{PA}} - \log_2 d \big\rfloor\big\}\Big\},
\label{eq:key_length}
\end{align}
with only the public record $\Omega$ specified in Sec.~\ref{sec:protocol}, then against arbitrary coherent attacks the output key is $\varepsilon_{\mathrm{joint}}$-secure under Eq.~\eqref{eq:sec_def} with
\begin{equation}
\varepsilon_{\mathrm{joint}} \le \varepsilon_{\mathrm{ph}} + \varepsilon_{\mathrm{pa}} + 2^{1-\ell_{\mathrm{ver}}}.
\label{eq:eps_joint}
\end{equation}
\end{theorem}

The operator-algebraic proof of Theorem~\ref{thm:finite} is presented in Appendix~\ref{app:finite}. Its architecture rests on four steps:

\emph{1. Whole-block binomial domination.} Eve's coherent measurement at the relay is an arbitrary instrument $\{M_{\boldsymbol{\xi}}\}$ acting on the optical modes sent to Charlie; it commutes with the shielded virtual-source label registers $A_0^N B_0^N$. Pulling the retained $L$-round test sum $X_{\boldsymbol{\xi}}=\sum_{k=1}^L P_k$ back to emission coordinates yields $\widetilde{X}_{\boldsymbol{\xi}}=\sum_{m\in\mathcal{K}(\boldsymbol{\xi})} P_{\mathrm{src},m}$, a subset sum of the $N$ mutually commuting projectors $\{P_{\mathrm{src},m}\}_{m=1}^N$. Because $0\preceq \widetilde{X}_{\boldsymbol{\xi}}\preceq X_N=\sum_{m=1}^N P_{\mathrm{src},m}$ and $[\widetilde{X}_{\boldsymbol{\xi}},X_N]=0$, functional calculus guarantees $g(\widetilde{X}_{\boldsymbol{\xi}})\preceq g(X_N)$ for every non-decreasing function $g:\mathbb{R}\to\mathbb{R}$. Summing over all announcements $\boldsymbol{\xi}$ collapses Eve's instrument by trace preservation ($\sum_{\boldsymbol{\xi}}M_{\boldsymbol{\xi}}^\dagger M_{\boldsymbol{\xi}}=\id$), leaving $\Tr[\rho_{A_0^N B_0^N} g(X_N)]=\E_{J\sim\mathrm{Bin}(N,Q)}[g(J)]$. For an optimal pair in Theorem~\ref{thm:rank1} with $H^*=h^*P_{\mathrm{src}}$ and $h^*>0$, complementary slackness gives $\Tr(P_{\mathrm{src}}Y_\varnothing^*)=0$ for the source slack $Y_\varnothing^*$. Thus the retained outcomes carry the full weight $Q$. The zero-multiplier case of Theorem~\ref{thm:opt} needs no such equality.

\emph{2. Pinching-free witness via Hirschman complex interpolation.} Lifting single-round matrix bounds to $L$ rounds via Hayashi's pinching inequality~\cite{ogawa2004,hayashi2002} can incur polynomial spectrum-counting factors. For $0<t<1$, applying Hirschman's three-lines theorem~\cite{hirschman1952,sutter2017} on the strip $0\le\operatorname{Re}\zeta\le 1$ to $F(\zeta)=R_{t,L}^{\zeta/2} S_L^{-\zeta/2} D_L^{-\zeta/2}$ constructs a positive definite $L$-round witness $\mathcal{W}_L=\int_{\mathbb{R}}\beta_t(y)F(1+iy)^\dagger F(1+iy)\,dy$ ($\int_{\mathbb{R}}\beta_t(y)\,dy=1$) satisfying both the vector-level H\"older bound $\bra{\psi}e^{-u X_{\boldsymbol{\xi}}}\ket{\psi}\le\bra{\psi}\mathcal{W}_L\ket{\psi}^t$ for every normalized state $\ket{\psi}$ and the $L$-round Alice-pinched bound $\mathcal{Z}_{A^L}(\mathcal{W}_L)\preceq\kappa^L D_L^{-1}$ without polynomial pinching factors.

\emph{3. Non-commuting binomial inversion and continuous spectral filtering.} Because $\mathcal{W}_L$ and $X_{\boldsymbol{\xi}}$ need not commute, we use compression. Compressing $e^{u(b-X_{\boldsymbol{\xi}})}$ onto any spectral bad subspace $B_b=\mathbf{1}\{\mathcal{W}_L<e^{-hb}\}$ yields $B_b e^{u(b-X_{\boldsymbol{\xi}})}B_b\preceq B_b$, which is equivalent by Lemma~\ref{lem:filter} to $B_b\preceq [(1-\lambda)\id+\lambda e^{u(b-X_{\boldsymbol{\xi}})}]^{-1}$ for every $\lambda\in(0,1]$. The right-hand side is an increasing function of $X_{\boldsymbol{\xi}}$, so at $b=z$ Eq.~\eqref{eq:binom_tail} bounds the global bad-subspace weight against $\mathrm{Bin}(N,Q)$ (reducing at $\lambda=1$ to the exponential-moment Chernoff threshold $z_{\mathrm{Ch}}=[N\ln(1+Q(e^u-1))+\ln(1/\varepsilon_{\mathrm{ph}})]/u$). Replacing the sharp step $B_z$ by the continuous filter $A_{\mathrm{good}}=\min\{\id,e^{hb/2}\mathcal{W}_L^{1/2}\}$, $B_{\mathrm{bad}}=\id-A_{\mathrm{good}}$ and integrating the logistic odds over the spectral threshold with $b=z-B_t\ln 2/h$ saves $B_t$ bits at zero extra failure probability.

\emph{4. Net-length announcement and Hermitian cross-term privacy amplification.} In the correctly decoded auxiliary protocol, fixing a positive-length record $j$ and an Alice string $\mathbf{a}$ restricts $\Pi_{j,\mathbf{a}}$ to one Alice block. Hence $\Pi_{j,\mathbf{a}}\mathcal W_L\Pi_{j,\mathbf{a}}\preceq\kappa^L\Pi_{j,\mathbf{a}}D_L^{-1}\Pi_{j,\mathbf{a}}$, where $D_L=D^{\otimes L}$. The diagonal entry $e^{-T_{\mathrm{sc}}(\mathbf{n})}$ of $D_L^{-1}$ can vary across compatible strings. The announced length gives a common bound via Eq.~\eqref{eq:Pija_bound}. In the Hermitian decomposition of Eq.~\eqref{eq:herm_split}~\cite{rt,trt}, averaging the Toeplitz second moment cancels terms with $\mathbf a\ne\mathbf a'$, yielding linear $\varepsilon_{\mathrm{ph}}$ scaling and $C_{\mathrm{PA}}\simeq 77.73$~bits at $\varepsilon_{\mathrm{ph}}=2\times 10^{-12}$, $\varepsilon_{\mathrm{pa}}=10^{-12}$. With $d$ chosen by Eq.~\eqref{eq:d_cap} or set to $L$ as specified above, the announced length takes at most $d$ positive values. For fixed relay announcements and verification seed, the syndrome, tag, and positive length thus give at most $2^{\lambda_{\mathrm{EC}}+\ell_{\mathrm{ver}}}d$ records, costing $\log_2 d\le\log_2 L$ bits for the length.

\emph{Relation to prior finite-key methods.} Combining linear count observables inside a single exponential moment is related in spirit to the Molina--Watrous product theorem~\cite{mw}, the Zhou--Sasaki--Koashi numerical method~\cite{zsk}, and marginal-constrained entropy accumulation~\cite{at}. Appendix~\ref{app:source} explains why a sector-diagonal test is insensitive to cross-sector coherence. Unlike Refs.~\cite{mw,zsk,at}, Theorem~\ref{thm:finite} evaluates conditional R\'enyi/von Neumann entropy directly across unpinched correct and error subspaces via complex operator interpolation, handles post-verification statistics on a random retained set $\mathcal{K}(\boldsymbol{\xi})$ without test sampling, and integrates continuous binomial spectral filtering with variable-length Hermitian cross-term hashing (whereas phase-error-correction proofs~\cite{koashi2009,hayashi2012,tsurumaru2020} and smooth-min-entropy variable-length analyses~\cite{tr,lh,vl} retain an $O(\sqrt{\varepsilon_{\mathrm{ph}}})$ smoothing cost).

\section{Gram-Matrix Collective-Attack Benchmark and Conditional Asymptotic Optimality}
\label{sec:gram}

Does the AOPE-SCS bound attain the maximum privacy entropy compatible with the specified source model and retained statistics? We answer this question by constructing an independent collective-attack upper benchmark over the full $4\times 4$ virtual-source Gram matrix $G=G_A\otimes G_B$ of Eq.~\eqref{eq:Gram_source}.

\subsection{Exact Collective-Attack Conditional-Entropy Minimization}
\label{sec:gram_primal}

For an i.i.d.\ collective attack on the pure virtual source with $G\succ0$, an isometry maps the signals to Charlie's announcement register and Eve's ancilla. In emission coordinates the subnormalized Gram blocks $\widehat Y_c\succeq0$ satisfy $\sum_c\widehat Y_c=G$ and $(\widehat Y_c)_{ij,ij}=\pi_{ij}p(c|ij)$, where $\pi_{ij}=G_{ij,ij}$. For retained outcomes write $Y_c=U_c\widehat Y_c U_c^\dagger$ in the coordinates of Table~\ref{tab:encodings}. Here $U_-=\id$ for IC, while $U_+=\id$ and $U_-=\id_A\otimes X_B$ for PC.

When constraints are imposed only on the retained announcement set $\mathcal{C}_{\mathrm{keep}}$, all discarded outcomes combine into a single positive semidefinite slack block $Y_\varnothing = G - \sum_{c\in\mathcal{C}_{\mathrm{keep}}} U_c^\dagger Y_c U_c \succeq 0$. On each retained branch $c\in\mathcal{C}_{\mathrm{keep}}$, define the base-2 quantum relative-entropy functional~\cite{winick2018}
\begin{align}
\mathcal{C}(Y_c) &= D_2\!\big(Y_c \,\Vert\, \ZA(Y_c)\big) \nonumber\\
&= \Tr\!\big(Y_c \log_2 Y_c\big) - \Tr\!\big(\ZA(Y_c)\log_2 \ZA(Y_c)\big),
\label{eq:C_func}
\end{align}
extended continuously to rank-deficient $Y_c\succeq 0$ on its support. In IC, $\mathcal{C}_{\mathrm{keep}}=\{-\}$ and the observed retained constraint set $\mathcal{D}_{\mathrm{obs}}$ fixes $\operatorname{diag}(Y_-)=\mathbf{d}_{\mathrm{obs}}=(d_{00},d_{01},d_{10},d_{11})$ with total retained click probability $q=\sum_{i,j}d_{ij}$. For PC with equal priors and intensities, $\mathcal{C}_{\mathrm{keep}}=\{+,-\}$ and $\mathcal{D}_{\mathrm{obs}}$ fixes the total retained click rate $q$ and error probability per emitted pair $e_{\mathrm{tot}}=qE_{\mathrm{bit}}$; by joint convexity of quantum relative entropy~\cite{liebruskai1973,lindblad1974} and label/port symmetry, this admits a port-symmetric minimizer with $\operatorname{diag}(Y_\pm)=\frac{1}{2}((q-e_{\mathrm{tot}})/2,e_{\mathrm{tot}}/2,e_{\mathrm{tot}}/2,(q-e_{\mathrm{tot}})/2)$.

\begin{proposition}[Gram-matrix collective-attack upper benchmark]
\label{prop:gram}
Fix the virtual-source Gram matrix $G\succ 0$ of Eq.~\eqref{eq:Gram_source} and observed retained statistics $\mathcal{D}_{\mathrm{obs}}$ as above with $q>0$ and a nonempty feasible set. Every feasible decomposition in
\begin{align}
\mathcal{F}(G,\mathcal{D}_{\mathrm{obs}}) = \bigg\{ \{Y_c\}_{c\in\mathcal{C}_{\mathrm{keep}}} :\ &Y_c\succeq 0,\ \{Y_c\}\in\mathcal{D}_{\mathrm{obs}}, \nonumber\\
&\sum_{c\in\mathcal{C}_{\mathrm{keep}}} U_c^\dagger Y_c U_c \preceq G \bigg\}
\label{eq:gram_feasible}
\end{align}
realizes an isometric i.i.d.\ collective attack compatible with Proposition~\ref{prop:source} and $\mathcal{D}_{\mathrm{obs}}$ whose per-round conditional privacy entropy is $\sum_{c\in\mathcal{C}_{\mathrm{keep}}}\mathcal{C}(Y_c)=q\,H(A|E,C,\mathrm{keep})$. Consequently, the convex optimization minimum
\begin{equation}
H_* = \min_{\{Y_c\}\in\mathcal{F}(G,\mathcal{D}_{\mathrm{obs}})} \sum_{c\in\mathcal{C}_{\mathrm{keep}}} \mathcal{C}(Y_c)
\label{eq:H_star}
\end{equation}
bounds $\limsup_N m_N/N$ if the minimizing i.i.d.\ realization yields at least $m_N$ private bits with probability tending to one at fixed secrecy error below $1/2$ (aborts count as zero). For the fixed raw-key map, Alice's output must be a function of her raw symbols and the public record. Tracing out the additional public data must restore the original i.i.d.\ marginal on the raw symbols, relay announcements and Eve. For Eq.~\eqref{eq:H_priv}, $\limsup_N H_{\rm priv}/N\le H_*$ also holds for frequencies tending to $\mathcal D_{\mathrm{obs}}$ with valid offline parameters, fixed $\varepsilon_{\rm ph},\varepsilon_{\rm pa}>0$ summing to less than $1/2$, uniformly bounded $f_{ij,N}-\ln\kappa_N$, and symmetric scores in PC (Appendix~\ref{app:gram}). Deducting the stipulated one-way cost, with $H(A|B,C,\mathrm{keep})=h_2(e_{\rm tot}/q)$ on the symmetric PC distribution, gives the matched benchmark
\begin{equation}
R_{\mathrm{Gram}} = \max\!\Big\{0,\ H_* - f_{\mathrm{EC}}\, q\, H(A|B,C,\mathrm{keep})\Big\}.
\label{eq:R_gram}
\end{equation}
\end{proposition}

\subsection{Rank-1 Dual Multiplier Theorem and Conditional Asymptotic Optimality}
\label{sec:rank1_opt}

At first sight, Theorem~\ref{thm:finite} tests only a single rank-1 direction $P=\prj{v}$ on the four-dimensional virtual source, whereas Proposition~\ref{prop:gram} constrains the full $4\times 4$ matrix inequality $\sum_{c\in\mathcal{C}_{\mathrm{keep}}}U_c^\dagger Y_c U_c \preceq G$, whose dual Lagrange multiplier $H\succeq 0$ could in principle have rank $2$, $3$, or $4$. Our next theorem shows that rank~$1$ is exact whenever $q<\gamma_1+\gamma_2$ and Slater's interior condition holds.

\begin{theorem}[Rank-1 dual source-constraint multiplier]
\label{thm:rank1}
Let $0<\gamma_1\le\gamma_2\le\gamma_3\le\gamma_4$ denote the eigenvalues of the virtual-source Gram matrix $G\succ 0$ in Eq.~\eqref{eq:Gram_source}, and let $q=\sum_{c\in\mathcal{C}_{\mathrm{keep}}}\Tr(Y_c)$ be the retained click probability per pulse pair under $\mathcal{D}_{\mathrm{obs}}$. Assume $\mathcal{F}(G,\mathcal{D}_{\mathrm{obs}})$ satisfies Slater's strict interior feasibility condition (so strong duality holds and an optimal primal-dual pair $(\{Y_c^*\},H^*)$ is attained, where $H^*\succeq 0$ is the dual multiplier for the source slack $Y_\varnothing=G-\sum_{c\in\mathcal{C}_{\mathrm{keep}}}U_c^\dagger Y_c U_c\succeq 0$). Whenever
\begin{equation}
q < \gamma_1 + \gamma_2,
\label{eq:rank1_cond}
\end{equation}
every optimal dual source multiplier satisfies $\operatorname{rank}(H^*)\le 1$. More generally, if $q<\sum_{k=1}^{r+1}\gamma_k$, then $\operatorname{rank}(H^*)\le r$.
\end{theorem}

The proof is short (full details in Appendix~\ref{app:gram}): by complementary slackness, $\Tr(H^* Y_\varnothing^*)=0$, so the range of $H^*\succeq 0$ lies inside $\ker(Y_\varnothing^*)$. If $\operatorname{rank}(H^*)\ge 2$, $\ker(Y_\varnothing^*)$ contains a two-dimensional orthogonal projector $\Pi_2$ on which $\Pi_2\sum_{c\in\mathcal{C}_{\mathrm{keep}}}U_c^\dagger Y_c^* U_c = \Pi_2 G$, forcing
\begin{align}
q &= \Tr\sum_{c\in\mathcal{C}_{\mathrm{keep}}} U_c^\dagger Y_c^* U_c
\ge \Tr\!\Big(\Pi_2\sum_{c\in\mathcal{C}_{\mathrm{keep}}} U_c^\dagger Y_c^* U_c\Big) \nonumber\\
&= \Tr(\Pi_2 G) \ge \gamma_1 + \gamma_2
\end{align}
by Ky Fan's eigenvalue variational principle~\cite{kyfan1949}, contradicting Eq.~\eqref{eq:rank1_cond}. The rank restriction applies only to the optimal dual test $H^*=h^*\prj{v^*}$. The primal blocks $Y_c^*$ may have higher rank.

Combining Theorem~\ref{thm:rank1} with the $t\downarrow 0$ limit of $R_t$ in Eq.~\eqref{eq:single_round} via Lieb's trace concavity theorem~\cite{lieb1973,tropp2012} yields conditional asymptotic privacy-entropy optimality.

\begin{theorem}[Conditional asymptotic privacy-entropy optimality]
\label{thm:opt}
Fix $G\succ0$, retained statistics $\mathcal D_{\mathrm{obs}}$ with $0<q<\gamma_1+\gamma_2$ satisfying Slater's condition in Eq.~\eqref{eq:gram_feasible}, and the raw-key map. Assume $\lambda_{\mathrm{EC}}^{(N)}/N\to f_{\mathrm{EC}}qH(A|B,C,\mathrm{keep})$. Let $\mathbf n$ and $\mathbf d_{\mathrm{obs}}$ denote the four counts and their limiting frequencies for IC, and $(L-M,M)$ and $(q-e_{\mathrm{tot}},e_{\mathrm{tot}})$ for PC. Consider any count sequence with $\mathbf n^{(N)}/N\to\mathbf d_{\mathrm{obs}}$ as $N\to\infty$. The length refers to Eq.~\eqref{eq:key_length} on verified blocks, with zero for $\lambda_{\rm EC}\ge L$. For fixed positive $(\varepsilon_{\mathrm{ph}},\varepsilon_{\mathrm{pa}},\ell_{\mathrm{ver}})$ with $\varepsilon_{\mathrm{ph}}+\varepsilon_{\mathrm{pa}}<1/2$, use the construction in Appendix~\ref{app:gram}. For $H^*=h^*P^*\ne0$ take $h_N=h^*$ and $P=P^*$. For $H^*=0$ use any admissible direction ($\prj{--}$ in PC), $h_N=t_N$, $F^*=0$ and $S_{\eta_N}=\id_4/4$. Take $\eta_N\downarrow0$, $t_N\downarrow0$, $Nt_N\to\infty$ and $t_N\|S_{\eta_N}^{-1}\|_\infty\to0$. Then
\begin{equation}
\lim_{N\to\infty} \frac{H_{\mathrm{priv}}(T_{\mathrm{sc}}^{(N)},L^{(N)})}{N} = H_*, \qquad
\lim_{N\to\infty} \frac{\ell^{(N)}}{N} = R_{\mathrm{Gram}}.
\label{eq:asymp_opt}
\end{equation}
Moreover, whenever an interior dual-optimal reference matrix $S^*\in\mathcal{T}_+$ ($S^*\succ 0$) exists, for $\mathbf{n}^{(N)}=N\mathbf{d}_{\mathrm{obs}}+O(1)$, setting $\eta_N=0$ and $t_N\propto N^{-1/2}$ gives finite-size shortfall $H_* - H_{\mathrm{priv}}/N = O(N^{-1/2})$.
\end{theorem}

Appendix~\ref{app:gram} proves Theorem~\ref{thm:opt}. For AOPE-SCS, asymptotic optimality concerns the privacy entropy for a fixed virtual source $G$, retained statistics $\mathcal{D}_{\mathrm{obs}}$, and one-way key map. We combine the discarded outcomes in $Y_\varnothing$. The rate $R_{\mathrm{Gram}}$ uses the one-way reconciliation cost in Eq.~\eqref{eq:R_gram}~\cite{devetak2005}. Optimality over source settings, reconciliation procedures, or two-way distillation remains a separate question.

\section{Numerical Results}
\label{sec:numerics}

We report the secret key rate $R=\ell/N$ in bits per emitted pulse pair. The links have equal length, with fiber attenuation $0.20$~dB/km, detector efficiency $\eta_d=0.60$, and dark-count probability $p_{\mathrm{dc}}=10^{-8}$ per gate. Both IC and PC require active phase compensation. We therefore use the same total insertion loss $\Lambda=2$~dB for both methods, including the prior protocols and the Gram benchmarks. We distribute this loss equally between the arms. For a total fiber distance $D$ in kilometers, the transmittance of each arm is $\eta=\eta_d\,10^{-(0.20D+\Lambda)/20}$.

For settings $(i,j)$, let $\alpha$ and $\beta$ denote the real field amplitudes, with $\alpha^2\le\mu_{Ai}$ and $\beta^2\le\mu_{Bj}$. The no-click probabilities at the two output ports are
\begin{equation}
\bar c_\pm=(1-p_{\mathrm{dc}})\exp[-\eta(\alpha\pm\beta)^2/2].
\end{equation}
A single click at port $\pm$ has probability $c_\pm=(1-\bar c_\pm)\bar c_\mp$. Misalignment exchanges the port labels with probability $E_d$. The IC method uses a near-vacuum amplitude of $10^{-4}$. The PC method uses amplitudes of opposite signs. We round the expected $n_{ij}$ for IC and $(L,M)$ for PC to integers. If a modeled count rounds to zero, we use $0.01$ in its place only when normalizing the design frequencies of the reference matrix $S$. The score and reconciliation cost use the rounded counts, including zeros.

\begin{table}[!htbp]
\caption{Secret key rates (bits per pulse pair) and positive-key cutoffs for $E_d=4\%$, $\eta_d=0.60$, and $\Lambda=2$~dB. Both finite-key columns use $N=10^{12}$. The ratios at $100$~km are relative to the prior protocol for each encoding.}
\label{tab:external}
\begin{ruledtabular}
\begin{tabular}{@{}lccc@{}}
Distance & Prior & AOPE-SCS & Gram limit \\
\colrule
\multicolumn{4}{c}{\textit{IC method}\quad (prior protocol IC-SCS~\cite{jiang})} \\
$0$~km & $5.573\times10^{-4}$ & $1.025\times10^{-3}$ & $1.026\times10^{-3}$ \\
$50$~km & $5.356\times10^{-5}$ & $9.911\times10^{-5}$ & $9.933\times10^{-5}$ \\
$100$~km & $4.579\times10^{-6}$ & $9.381\times10^{-6}$ & $9.451\times10^{-6}$ \\
Rate ratio & $1.00\times$ & $\bm{2.05\times}$ & $2.06\times$ \\
$150$~km & $2.100\times10^{-7}$ & $7.844\times10^{-7}$ & $8.063\times10^{-7}$ \\
$175$~km & $0$ & $1.833\times10^{-7}$ & $1.953\times10^{-7}$ \\
Cutoff & $169$~km & $205$~km & $208$~km \\
\colrule
\multicolumn{4}{c}{\textit{PC method}\quad (prior protocol PC-SCS~\cite{shan})} \\
$0$~km & $7.627\times10^{-4}$ & $2.925\times10^{-3}$ & $2.927\times10^{-3}$ \\
$50$~km & $7.344\times10^{-5}$ & $2.931\times10^{-4}$ & $2.935\times10^{-4}$ \\
$100$~km & $6.591\times10^{-6}$ & $2.909\times10^{-5}$ & $2.921\times10^{-5}$ \\
Rate ratio & $1.00\times$ & $\bm{4.41\times}$ & $4.43\times$ \\
$150$~km & $4.236\times10^{-7}$ & $2.808\times10^{-6}$ & $2.847\times10^{-6}$ \\
$175$~km & $3.616\times10^{-8}$ & $8.248\times10^{-7}$ & $8.470\times10^{-7}$ \\
Cutoff & $181$~km & $228$~km & $230$~km \\
\end{tabular}
\end{ruledtabular}
\end{table}

\begin{figure*}[t]
\centering
\includegraphics[width=0.95\textwidth]{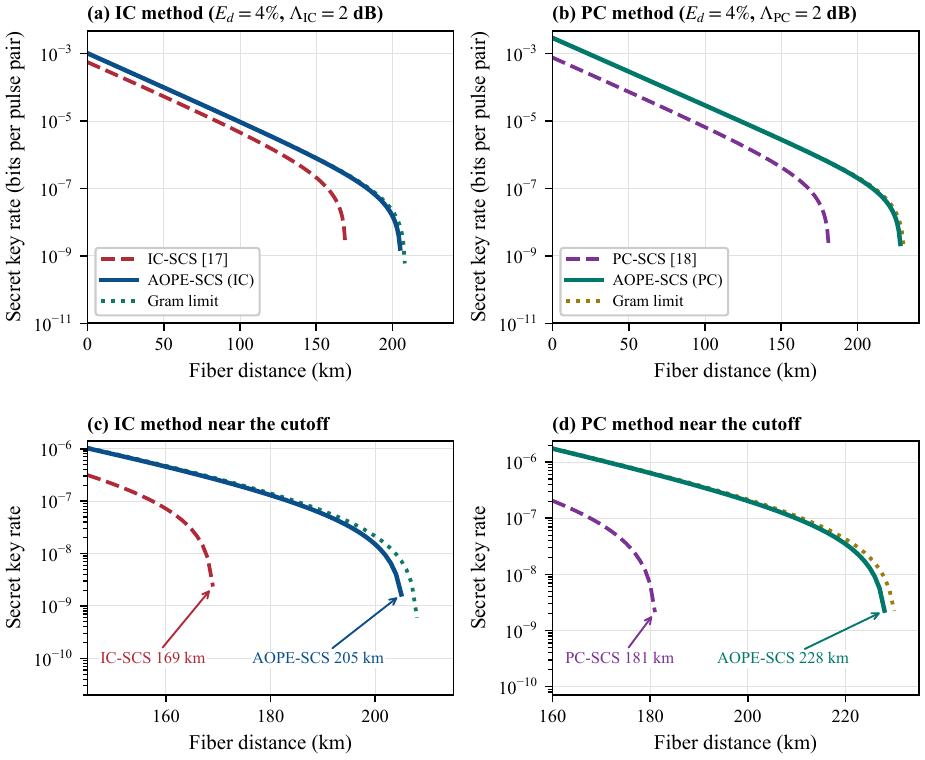}
\caption{Secret key rate versus total fiber distance for $N=10^{12}$ pulse pairs and $E_d=4\%$. Both encodings use $60\%$ detector efficiency and $2$~dB total insertion loss. The solid curves show AOPE-SCS with (a) IC and (b) PC. The dashed curves show IC-SCS~\cite{jiang} and PC-SCS~\cite{shan}, respectively. The dotted curves show the Gram limits with source settings reoptimized at each distance. Panels (c) and (d) enlarge the regions near the cutoffs.}
\label{fig:key_rates}
\end{figure*}

We set $\varepsilon_{\mathrm{ph}}=2\times10^{-12}$, $\varepsilon_{\mathrm{pa}}=10^{-12}$, and $\ell_{\mathrm{ver}}=40$. For reconciliation we use $f_{\mathrm{EC}}=1.20$ and
\begin{equation}
\lambda_{\mathrm{EC}}=\max\{\lceil f_{\mathrm{EC}} H_{\mathrm{EC}}\rceil,\ \lceil H_{\mathrm{EC}}\rceil+30\}.
\label{eq:lambda_ec}
\end{equation}
Here $h_2$ is the binary entropy and $n_{\cdot j}=n_{0j}+n_{1j}$. We use $H_{\mathrm{EC}}=\sum_j n_{\cdot j} h_2(n_{0j}/n_{\cdot j})$ for IC, omitting empty classes, and $H_{\mathrm{EC}}=Lh_2(M/L)$ for PC. We select the source parameters, scoring weights, and syndrome budget from the model before observing each block.

\subsection{Transmission distance}
\label{sec:external}

At $100$~km, AOPE-SCS with IC achieves $2.05$ times the rate of IC-SCS~\cite{jiang}, and AOPE-SCS with PC achieves $4.41$ times the rate of PC-SCS~\cite{shan} [Fig.~\ref{fig:key_rates}(a,b) and Table~\ref{tab:external}]. With PC, Bob obtains the error count after verification, so the clicks that PC-SCS would sacrifice for testing can contribute to the key. With IC, the two values of Bob's setting have different conditional error rates. Accounting for this difference reduces the syndrome budget compared with using a single average error rate. Both methods preserve the coherence between correct and erroneous events described in Sec.~\ref{sec:coherence}. 

At $100$~km the finite-key rates reach $99.26\%$ of the reoptimized Gram limit for IC and $99.58\%$ for PC. At longer distances, fewer clicks survive and the finite-key cost per click increases. Figures~\ref{fig:key_rates}(c,d) show that AOPE-SCS extends the positive-key distance by $36$~km for IC and $47$~km for PC. The respective gaps to the Gram cutoffs are $3$ and $2$~km.

\subsection{Block size}
\label{sec:blocksize}

\begin{figure*}[t]
\centering
\includegraphics[width=0.89\textwidth]{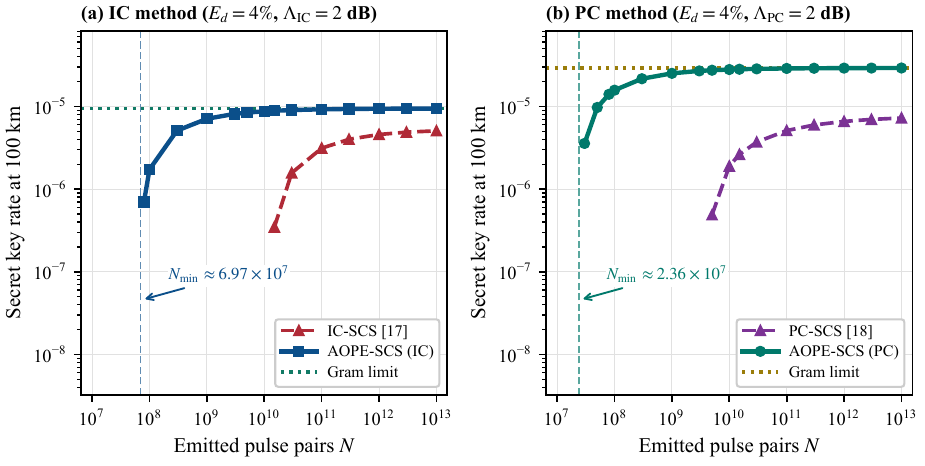}
\caption{Secret key rate versus block size $N$ at $100$~km and $E_d=4\%$, with $\eta_d=0.60$ and $\Lambda=2$~dB for both encodings. Squares and circles show AOPE-SCS with (a) IC and (b) PC. Triangles show IC-SCS~\cite{jiang} and PC-SCS~\cite{shan}. The logarithmic axes show only positive rates. Vertical dashed lines mark the estimated onset of positive key generation for AOPE-SCS. Horizontal dotted lines give the Gram limits at the source settings optimized for $N=10^{12}$.}
\label{fig:blocksize}
\end{figure*}

\begin{figure*}[t]
\centering
\includegraphics[width=0.89\textwidth]{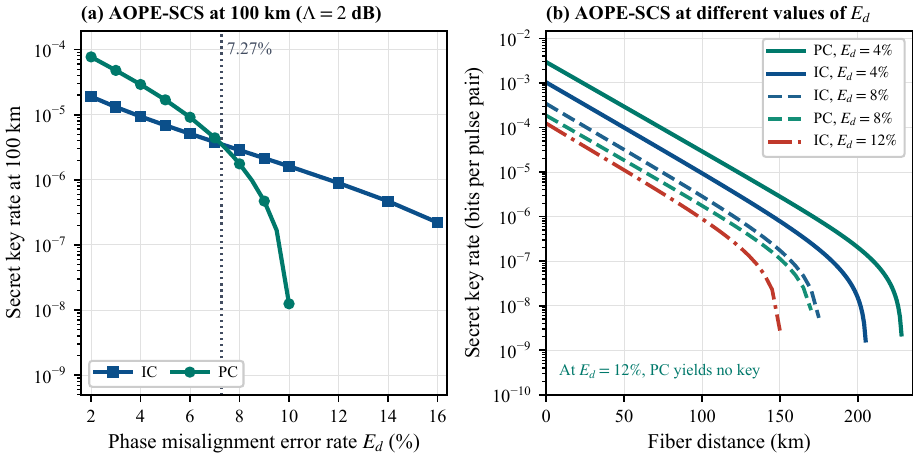}
\caption{Effect of phase misalignment $E_d$ on AOPE-SCS for $N=10^{12}$, $\eta_d=0.60$, and $\Lambda=2$~dB for both encodings. (a) At $100$~km, the vertical line marks the crossover at $E_d\simeq 7.27\%$. (b) Secret key rate versus distance at $E_d=4\%$, $8\%$, and $12\%$. At $12\%$, PC yields no positive key at any sampled distance.}
\label{fig:crossover}
\end{figure*}

At fixed source and channel settings, $L$ grows on average in proportion to $N$. The binomial threshold $z$ in Eq.~\eqref{eq:binom_tail} exceeds the mean $NQ$ to allow for statistical fluctuations. This costs $h(z-NQ)/(L\ln 2)$ bits per click in Eq.~\eqref{eq:H_priv}. In short blocks, this penalty and the fixed deductions in Eq.~\eqref{eq:key_length} can exhaust the entropy left after reconciliation. Near the Gram limit, longer blocks add little to the rate.

At $100$~km, our numerical search gives positive-key thresholds of approximately $6.97\times10^7$ pulse pairs for AOPE-SCS with IC and $2.36\times10^7$ with PC [Fig.~\ref{fig:blocksize}]. The corresponding prior protocols require about $180$ and $169$ times as many pulse pairs. At $N=10^{10}$, IC-SCS yields no key, while PC-SCS achieves $1.894\times10^{-6}$ bits per pulse pair. At this block size, the IC and PC rates of AOPE-SCS reach $92.4\%$ and $95.7\%$ of the respective Gram benchmarks in Fig.~\ref{fig:blocksize}. These model estimates exclude decoding failures.

\subsection{Phase misalignment}
\label{sec:crossover}

The PC method uses both ports and sends a signal in every round, giving it a higher rate at small $E_d$. A wrong port label preserves the click count $L$ but reverses Bob's bit-flip decision. Each additional error reduces the block score by $f_C-f_E$. A higher expected error rate also increases the required reconciliation budget.

With IC, most correct clicks come from rounds with a signal in just one arm. The two port probabilities are then nearly equal ($c_+\simeq c_-$), so exchanging the port labels has little effect on these clicks. Misalignment mainly redirects double-signal events into the dark port. Reducing the sending probabilities suppresses these events, whose frequency is $p_Ap_B$.

At $100$~km, PC gives a higher rate up to the crossover at $E_d\simeq7.27\%$, where both methods yield approximately $3.52\times10^{-6}$ bits per pulse pair [Fig.~\ref{fig:crossover}(a)]. Above the crossover, IC gives a higher rate. The ordering of the positive-key distances also changes [Fig.~\ref{fig:crossover}(b)]. At $E_d=4\%$, PC reaches $228$~km and IC reaches $205$~km. At $8\%$, the last positive points on the $5$~km grid are $175$~km for IC and $170$~km for PC. At $12\%$, IC still yields a positive key at $150$~km, while PC yields none on the simulated grid.

\section{Conclusion}
\label{sec:conclusion}

We have introduced AOPE-SCS, a single protocol with two encoding methods and a unified proof of composable finite-key security against arbitrary coherent attacks. The IC and PC methods differ in the signals they prepare and the clicks they retain. A common two-state virtual-source model allows us to derive the same key-length formula for both methods. Complex operator interpolation and continuous binomial spectral filtering preserve coherence between correct and erroneous events, and the protocol uses all retained rounds without random test sampling.

We have established sufficient conditions for AOPE-SCS to achieve asymptotically optimal privacy entropy. For a fixed virtual source and retained statistics, the certified privacy entropy per pulse pair then converges to the collective-attack limit. Both methods come close to their matched one-way Gram benchmarks even at finite block sizes. In simulations with $10^{12}$ pulse pairs, $4\%$ misalignment, $60\%$ detector efficiency and $2$~dB total insertion loss, the IC and PC rates at $100$~km fall short of their respective Gram limits by only $0.74\%$ and $0.42\%$.

At $100$~km, AOPE-SCS with IC achieves $2.05$ times the key rate of IC-SCS~\cite{jiang} and extends the positive-key distance from $169$ to $205$~km. With PC, the rate is $4.41$ times that of PC-SCS~\cite{shan}, and the positive-key distance increases from $181$ to $228$~km. Both methods also substantially reduce the block size needed to generate a positive key.

The choice of encoding depends on interferometer alignment. PC gives higher rates at low misalignment by using both output ports. IC tolerates larger phase errors because most correct clicks come from rounds with a signal in only one arm. AOPE-SCS thus accommodates different alignment conditions within a single security framework.

\section*{funding}
{This work was supported by National Cryptologic Science Fund of China No. 2026NCSF02038; Shandong Provincial Natural Science Foundation Grant No. ZR2026LLZ002; National Natural Science Foundation of China Grant Nos. 12374473, 12174215, 12104184; Quantum Science and Technology-National Science and Technology Major Project No. 2021ZD0300705; the Taishan Scholars Program.}

\appendix

\section{Proof of Two-State Virtual-Source Reduction and Sector Pinching}
\label{app:source}

\subsection{Proof of Proposition~\ref{prop:source}}
Consider round $m$ for sender $r\in\{A,B\}$. Let $\sigma_{r,0},\sigma_{r,1}$ act on the composite Hilbert space $\mathcal{H}_{\mathrm{all}}$ of all optical and passive side-channel modes leaving transmitter $r$, with vacuum state $\ket{\mathrm{vac}}\in\mathcal{H}_{\mathrm{all}}$ satisfying $\bra{\mathrm{vac}}\sigma_{r,k}\ket{\mathrm{vac}}=w_{rk}\ge v_{rk}$ ($k\in\{0,1\}$) and $v_{r0}+v_{r1}>1$. Introducing a purifying ancilla $\mathcal{H}_{\mathrm{pur}}$, choose purifications $\ket{\Psi_{rk}}\in\mathcal{H}_{\mathrm{all}}\otimes\mathcal{H}_{\mathrm{pur}}$ of $\sigma_{r,k}$ decomposed orthogonally along $\ket{\mathrm{vac}}\otimes\mathcal{H}_{\mathrm{pur}}$ as
\begin{equation}
\ket{\Psi_{rk}} = \sqrt{w_{rk}}\,\ket{\mathrm{vac}}\otimes\ket{\chi_{rk}} + \sqrt{1-w_{rk}}\,\ket{\Phi_{rk}^\perp},
\label{eq:purif}
\end{equation}
where $(\prj{\mathrm{vac}}\otimes\id_{\mathrm{pur}})\ket{\Phi_{rk}^\perp}=0$ and $\|\chi_{rk}\|=\|\Phi_{rk}^\perp\|=1$. Because $\sigma_{r,1}=\Tr_{\mathrm{pur}}\prj{\Psi_{r1}}$ is invariant under any unitary on $\mathcal{H}_{\mathrm{pur}}$, choosing a purification unitary $W_{\mathrm{pur}}$ on $\mathcal{H}_{\mathrm{pur}}$ that maps $\ket{\chi_{r1}}$ to $\ket{\chi_{r0}}$ yields $\ket{\widetilde{\Psi}_{r1}}=(\id_{\mathrm{all}}\otimes W_{\mathrm{pur}})\ket{\Psi_{r1}}=\sqrt{w_{r1}}\,\ket{\mathrm{vac}}\otimes\ket{\chi_{r0}}+\sqrt{1-w_{r1}}\,\ket{\widetilde{\Phi}_{r1}^\perp}$, whose inner product with $\ket{\Psi_{r0}}$ satisfies
\begin{align}
&\operatorname{Re}\braket{\Psi_{r0}|\widetilde{\Psi}_{r1}} \nonumber\\
&\quad= \sqrt{w_{r0}w_{r1}} + \sqrt{(1-w_{r0})(1-w_{r1})}\operatorname{Re}\braket{\Phi_{r0}^\perp|\widetilde{\Phi}_{r1}^\perp} \nonumber\\
&\quad\ge \sqrt{w_{r0}w_{r1}} - \sqrt{(1-w_{r0})(1-w_{r1})} \ge g_r > 0,
\label{eq:overlap_floor}
\end{align}
because $x\mapsto\sqrt{x}$ is increasing, $x\mapsto\sqrt{1-x}$ is decreasing, and $v_{r0}+v_{r1}>1$. Let $s_r=|\braket{\Psi_{r0}|\widetilde{\Psi}_{r1}}|\ge g_r$, and adjust the global phase of $\ket{\widetilde{\Psi}_{r1}}$ so $\braket{\Psi_{r0}|\widetilde{\Psi}_{r1}}=s_r\in[g_r,1]$.

Now take two pure virtual qubit states $\ket{\varphi_{r0}},\ket{\varphi_{r1}}$ with $\braket{\varphi_{r0}|\varphi_{r1}}=g_r$, and define a single-ancilla qubit state $\ket{\alpha_0}=\ket{0}$, $\ket{\alpha_1}=(g_r/s_r)\ket{0}+\sqrt{1-(g_r/s_r)^2}\,\ket{1}$. Because $\braket{\Psi_{r0}|\widetilde{\Psi}_{r1}}\braket{\alpha_0|\alpha_1}=s_r(g_r/s_r)=g_r=\braket{\varphi_{r0}|\varphi_{r1}}$, the two pairs $\{\ket{\varphi_{rk}}\}_{k=0,1}$ and $\{\ket{\Psi_{rk}'}=\ket{\widetilde{\Psi}_{rk}}\otimes\ket{\alpha_k}\}_{k=0,1}$ have identical Gram matrices ($\ket{\widetilde{\Psi}_{r0}}\equiv\ket{\Psi_{r0}}$). Hence there exists an isometry $V_r:\operatorname{span}\{\ket{\varphi_{r0}},\ket{\varphi_{r1}}\}\to\mathcal{H}_{\mathrm{all}}\otimes\mathcal{H}_{\mathrm{pur}}\otimes\mathbb{C}^2$ satisfying $V_r\ket{\varphi_{rk}}=\ket{\Psi_{rk}'}$. Defining the setting-independent local CPTP map $\mathcal{E}_r(\cdot)=\Tr_{\mathrm{pur},\mathbb{C}^2}[V_r(\cdot)V_r^\dagger]$ gives $\mathcal{E}_r(\prj{\varphi_{rk}})=\sigma_{r,k}$ for both $k\in\{0,1\}$. Since each local map $\mathcal{E}_r^{(m)}$ is independent of the sender's previous settings, the $N$-round tensor product $\bigotimes_{m=1}^N (\mathcal{E}_A^{(m)}\otimes\mathcal{E}_B^{(m)})$ is a product channel acting solely on the emitted signal systems and can be absorbed into Eve's coherent attack, reducing the physical protocol to the ideal pure virtual source $\sum_{i\in\{0,1\}}\sqrt{\Pr_r(i)}\,\ket{i}_{r_0}\otimes\ket{\varphi_{ri}}$ with reduced label density matrix $(\rho_{r_0})_{ik}=\sqrt{\Pr_r(i)\Pr_r(k)}\braket{\varphi_{rk}|\varphi_{ri}}=(G_r)_{ik}$. Finally, the pure-state pair $\ket{\varphi_{r0}^{\mathrm{ext}}}=\sqrt{v_{r0}}\ket{\mathrm{vac}}+\sqrt{1-v_{r0}}\ket{1_\perp}$, $\ket{\varphi_{r1}^{\mathrm{ext}}}=\sqrt{v_{r1}}\ket{\mathrm{vac}}-\sqrt{1-v_{r1}}\ket{1_\perp}$ satisfies Eq.~\eqref{eq:vac_bound} with equality and has Gram matrix $G_r$, proving that $G=G_A\otimes G_B$ is both conservative and physically attainable under Eq.~\eqref{eq:vac_bound}. \qed

\subsection{Sector-Diagonal Tests}
Define $\mathcal D_{\mathrm{sec}}(X)=\Pi_C X\Pi_C+\Pi_E X\Pi_E$ for the two sectors in Sec.~\ref{sec:coherence}. For any observable $W=\mathcal D_{\mathrm{sec}}(W)$, cyclicity of the trace gives
\[
 \Tr(W\tau)=\Tr[W\mathcal D_{\mathrm{sec}}(\tau)].
\]
Such a test is insensitive to cross-sector coherence in $\tau$. Restricting the reference matrix $S$ to sector-diagonal blocks leaves the state $\tau$ unchanged. In the PC example, applying $\mathcal D_{\mathrm{sec}}$ to $\tau$ removes the cross term in Eq.~\eqref{eq:coherence_term}. The condition $S=\ZA(S)$ in Theorem~\ref{thm:finite} permits coherence between Bob's two labels within each Alice block.

\section{Complete Proof of Theorem~\ref{thm:finite}}
\label{app:finite}

We prove Theorem~\ref{thm:finite} in four self-contained lemmas covering whole-block binomial domination, Hirschman three-lines vector interpolation, non-commuting binomial inversion with continuous spectral filtering, and variable-length Hermitian cross-term Toeplitz privacy amplification.

\begin{lemma}[Whole-block binomial domination under coherent attacks]
\label{lem:binom}
Let $\rho_{A_0^N B_0^N C^N}=\bigotimes_{m=1}^N \prj{\Psi_{\mathrm{src}}}_{A_{0,m}B_{0,m}C_m}$ be the $N$-round virtual-source purification with reduced label marginal $\rho_{A_0^N B_0^N}=G^{\otimes N}$ (in the canonical purification basis), and let $\{M_{\boldsymbol{\xi}}:\mathcal{H}_{C^N}\to\mathcal{H}_E\}_{\boldsymbol{\xi}}$ be any quantum instrument executed by Eve ($\sum_{\boldsymbol{\xi}}M_{\boldsymbol{\xi}}^\dagger M_{\boldsymbol{\xi}}=\id_{C^N}$). Write $\mathcal K=\mathcal K(\boldsymbol\xi)$, $L=|\mathcal K|$ and $M'_{\boldsymbol\xi}=\id_{A_0^N B_0^N}\otimes M_{\boldsymbol\xi}$. In the coordinates of Table~\ref{tab:encodings} let
\[
 \omega_{\boldsymbol\xi}=U_{\boldsymbol\xi}
 \Tr_{A_0^{\bar{\mathcal K}}B_0^{\bar{\mathcal K}}}
 [M'_{\boldsymbol\xi}\rho (M'_{\boldsymbol\xi})^\dagger]
 U_{\boldsymbol\xi}^\dagger .
\]
Here $U_{\boldsymbol\xi}$ acts trivially on Eve. It is the identity for IC and flips Bob's retained labels on port $-$ only for PC. Put $X_{\boldsymbol\xi}=\sum_{r=1}^L P_r$ (zero if $L=0$). Then for every non-decreasing $g:\mathbb R\to\mathbb R$,
\begin{equation}
\sum_{\boldsymbol{\xi}} \Tr\!\Big[\omega_{\boldsymbol{\xi}}\big(g(X_{\boldsymbol{\xi}})\otimes\id_E\big)\Big]
\le \sum_{j=0}^{N} \binom{N}{j} Q^j (1-Q)^{N-j} g(j),
\label{eq:binom_dom}
\end{equation}
where $Q=\Tr(G P_{\mathrm{src}})$.
\end{lemma}

\begin{proof}
Pulling $X_{\boldsymbol{\xi}}$ back through Bob's local unitary $U_{\boldsymbol{\xi}}$ and tensoring identities on the discarded positions $\bar{\mathcal{K}}(\boldsymbol{\xi})=\{1,\dots,N\}\setminus\mathcal{K}(\boldsymbol{\xi})$ produces $\widetilde{X}_{\boldsymbol{\xi}}=\sum_{m\in\mathcal{K}(\boldsymbol{\xi})} P_{\mathrm{src},m}$ on $A_0^N B_0^N$ (noting $(\id_A\otimes X_B)\prj{--}(\id_A\otimes X_B)=\prj{--}$ for PC and $U_{\boldsymbol{\xi}}=\id$ in emission coordinates for IC). Because $\{P_{\mathrm{src},m}\}_{m=1}^N$ act on distinct rounds, they are mutually commuting orthogonal projectors. Hence $\widetilde{X}_{\boldsymbol{\xi}}$ and $X_N=\sum_{m=1}^N P_{\mathrm{src},m}$ commute and satisfy $0\preceq \widetilde{X}_{\boldsymbol{\xi}}\preceq X_N$ on every joint eigenspace, which implies $g(\widetilde{X}_{\boldsymbol{\xi}})\preceq g(X_N)$ for any non-decreasing $g$. Since $M_{\boldsymbol{\xi}}$ acts only on $C^N$, cycling the trace gives
\begin{align}
&\sum_{\boldsymbol{\xi}} \Tr\!\Big[\omega_{\boldsymbol{\xi}}\big(g(X_{\boldsymbol{\xi}})\otimes\id_E\big)\Big] \nonumber\\
&\quad= \sum_{\boldsymbol{\xi}} \Tr\!\Big[\rho_{A_0^N B_0^N C^N}\big(g(\widetilde{X}_{\boldsymbol{\xi}})\otimes M_{\boldsymbol{\xi}}^\dagger M_{\boldsymbol{\xi}}\big)\Big] \nonumber\\
&\quad\le \Tr\!\Big[\rho_{A_0^N B_0^N C^N}\Big(g(X_N)\otimes \sum_{\boldsymbol{\xi}} M_{\boldsymbol{\xi}}^\dagger M_{\boldsymbol{\xi}}\Big)\Big] \nonumber\\
&\quad= \Tr\!\big[G^{\otimes N} g(X_N)\big].
\end{align}
Under $G^{\otimes N}$, $\{P_{\mathrm{src},m}\}_{m=1}^N$ are independent Bernoulli$(Q)$ projectors, so $X_N\sim\mathrm{Bin}(N,Q)$, yielding Eq.~\eqref{eq:binom_dom}.
\end{proof}

\begin{lemma}[Hirschman complex-interpolated $L$-round witness]
\label{lem:hirschman}
Assume $0<t\le 1$, $u=th>0$, $S=\ZA(S)\succ 0$, $D=e^F$ with $F$ real diagonal, and $\ZA(R_t)\preceq\kappa S$ with $R_t=(S^{t/2}D^{t/2}e^{-uP}D^{t/2}S^{t/2})^{1/t}$. On $L\ge 1$ retained rounds, write $S_L=S^{\otimes L}$, $D_L=D^{\otimes L}$, $R_{t,L}=R_t^{\otimes L}$, and $X_{\boldsymbol{\xi}}=\sum_{r=1}^L P_r$. Define for $0<t<1$ the Hirschman probability density on $\mathbb{R}$~\cite{hirschman1952,sutter2017} ($\int_{-\infty}^{\infty}\beta_t(y)\,dy = 1$),
\begin{equation}
\beta_t(y) = \frac{\sin(\pi t)}{2t\big[\cosh(\pi y)+\cos(\pi t)\big]} > 0,
\end{equation}
and the positive definite $L$-round operator (tensored with $\id_E$ when acting with Eve's system)
\begin{equation}
\mathcal{W}_L = \begin{cases}
\displaystyle\int_{-\infty}^{\infty}\beta_t(y)\, F(1+iy)^\dagger F(1+iy)\,dy, & 0<t<1,\\[8pt]
D_L^{-1/2} S_L^{-1/2} R_{1,L} S_L^{-1/2} D_L^{-1/2}, & t=1,
\end{cases}
\label{eq:Y_def}
\end{equation}
where $F(\zeta)=R_{t,L}^{\zeta/2} S_L^{-\zeta/2} D_L^{-\zeta/2}$ for $\zeta\in\mathbb{C}$ ($0\le\operatorname{Re}\zeta\le 1$). Then:
\begin{enumerate}
\item[(a)] $\mathcal{Z}_{A^L}(\mathcal{W}_L) \preceq \kappa^L D_L^{-1}$;
\item[(b)] for every normalized vector $\ket{\psi}\in\mathcal{H}_{A^L B^L E}$,
\begin{equation}
\bra{\psi}\big(e^{-u X_{\boldsymbol{\xi}}}\otimes\id_E\big)\ket{\psi}
\le \Big(\bra{\psi}(\mathcal{W}_L\otimes\id_E)\ket{\psi}\Big)^t.
\label{eq:vec_holder}
\end{equation}
\end{enumerate}
\end{lemma}

\begin{proof}
For part~(a), note that $S_L=\mathcal{Z}_{A^L}(S_L)$ and $D_L=\mathcal{Z}_{A^L}(D_L)$ are both block-diagonal across Alice's computational basis $\ket{\mathbf{a}}_{A^L}$, so for every $y\in\mathbb{R}$ the operator $M(y)=S_L^{-(1+iy)/2}D_L^{-(1+iy)/2}$ commutes with the Alice-basis projectors and obeys $\mathcal{Z}_{A^L}[M(y)^\dagger R_{t,L} M(y)]=M(y)^\dagger \mathcal{Z}_{A^L}(R_{t,L}) M(y)$. Since $R_{t,L}=R_t^{\otimes L}$ and $\ZA$ is a completely positive map with $0\preceq\ZA(R_t)\preceq\kappa S$, tensoring $L$ times yields $\mathcal{Z}_{A^L}(R_{t,L})=[\ZA(R_t)]^{\otimes L}\preceq \kappa^L S_L$. Moreover, since $R_{t,L}\succ 0$ is Hermitian, $(R_{t,L}^{(1+iy)/2})^\dagger (R_{t,L}^{(1+iy)/2}) = R_{t,L}^{(1-iy)/2} R_{t,L}^{(1+iy)/2} = R_{t,L}$, so $F(1+iy)^\dagger F(1+iy)=M(y)^\dagger R_{t,L} M(y)$. Therefore
\begin{align}
\mathcal{Z}_{A^L}\!\big[F(1+iy)^\dagger F(1+iy)\big]
&= M(y)^\dagger \mathcal{Z}_{A^L}(R_{t,L}) M(y) \nonumber\\
&\preceq \kappa^L M(y)^\dagger S_L M(y) \nonumber\\
&= \kappa^L D_L^{-(1-iy)/2} D_L^{-(1+iy)/2} \nonumber\\
&= \kappa^L D_L^{-1},
\end{align}
where we used $S_L^{-(1-iy)/2} S_L S_L^{-(1+iy)/2}=\id$. Integrating against the probability measure $\beta_t(y)\,dy$ gives $\mathcal{Z}_{A^L}(\mathcal{W}_L)\preceq \kappa^L D_L^{-1}$ (and at $t=1$ from $y=0$).

For part~(b), at $t=1$ we have $R_1=S^{1/2}D^{1/2}e^{-uP}D^{1/2}S^{1/2}$, so $\mathcal{W}_L=e^{-u X_{\boldsymbol{\xi}}}$ and Eq.~\eqref{eq:vec_holder} holds with equality. Now suppose $0<t<1$ and write $B_{u,L}=e^{-u X_{\boldsymbol{\xi}}/2}=(e^{-uP/2})^{\otimes L}$. By definition of $R_t$,
\begin{equation}
R_t^t = S^{t/2} D^{t/2} e^{-uP} D^{t/2} S^{t/2} = A A^\dagger,
\end{equation}
where $A=S^{t/2} D^{t/2} e^{-uP/2}$ is invertible. By polar decomposition, $(A A^\dagger)^{1/2} = A U_{\mathrm{pol}}$ for a single-round unitary $U_{\mathrm{pol}}$, which means $R_t^{t/2} = S^{t/2} D^{t/2} e^{-uP/2} U_{\mathrm{pol}}$. Multiplying on the left by $D^{-t/2} S^{-t/2}$ and tensoring $L$ times gives $F(t)^\dagger = D_L^{-t/2} S_L^{-t/2} R_{t,L}^{t/2} = B_{u,L} U_{\mathrm{pol}}^{\otimes L}$, or equivalently $F(t) = (U_{\mathrm{pol}}^{\otimes L})^\dagger B_{u,L}$. Fix any normalized vector $\ket{\psi}$ (suppressing $\otimes\id_E$ for readability) with $\|B_{u,L}\ket{\psi}\|>0$, so that
\begin{align}
\|F(t)\ket{\psi}\| &= \|(U_{\mathrm{pol}}^{\otimes L})^\dagger B_{u,L}\ket{\psi}\| \nonumber\\
&= \|B_{u,L}\ket{\psi}\| = \bra{\psi}e^{-u X_{\boldsymbol{\xi}}}\ket{\psi}^{1/2}.
\end{align}
Define the constant unit vector $\ket{\chi}=F(t)\ket{\psi}/\|F(t)\ket{\psi}\|$ (independent of $\zeta$) and consider the scalar analytic function $f(\zeta)=\bra{\chi}F(\zeta)\ket{\psi}$ on the closed strip $0\le\operatorname{Re}\zeta\le 1$.
At $\zeta=t$, $f(t)=\bra{\chi}F(t)\ket{\psi}=\|F(t)\ket{\psi}\|=\|B_{u,L}\ket{\psi}\|$.
On the left boundary $\zeta=iy$ ($y\in\mathbb{R}$), $F(iy)=R_{t,L}^{iy/2} S_L^{-iy/2} D_L^{-iy/2}$ is a product of three unitaries, so $|f(iy)|\le \|\chi\|\,\|F(iy)\ket{\psi}\|=1$.
On the right boundary $\zeta=1+iy$ ($y\in\mathbb{R}$), Cauchy--Schwarz gives $|f(1+iy)|^2 \le \|\chi\|^2 \|F(1+iy)\ket{\psi}\|^2 = \bra{\psi}F(1+iy)^\dagger F(1+iy)\ket{\psi}$.
Applying Hirschman's sharp three-lines subharmonic Poisson representation for $\ln|f(\zeta)|$ on $0\le\operatorname{Re}\zeta\le 1$~\cite{hirschman1952,sutter2017} (with left kernel $(1-t)\beta_{1-t}(y)$ where $\ln|f(iy)|\le 0$, and right kernel $t\,\beta_t(y)$), and then Jensen's inequality to $\ln(\cdot)$ over the probability density $\beta_t(y)\,dy$, gives
\begin{align}
\ln\bra{\psi}e^{-u X_{\boldsymbol{\xi}}}\ket{\psi}
&= 2\ln|f(t)| \nonumber\\
&\le \int_{-\infty}^{\infty} (1-t)\beta_{1-t}(y)\ln|f(iy)|^2\,dy \nonumber\\
&\quad + t\int_{-\infty}^{\infty} \beta_t(y)\ln|f(1+iy)|^2\,dy \nonumber\\
&\le t\int_{-\infty}^{\infty} \beta_t(y)\ln\|F(1+iy)\ket{\psi}\|^2\,dy \nonumber\\
&\le t\ln\int_{-\infty}^{\infty} \beta_t(y)\|F(1+iy)\ket{\psi}\|^2\,dy \nonumber\\
&= t\ln\bra{\psi}\mathcal{W}_L\ket{\psi}.
\end{align}
Exponentiating both sides proves Eq.~\eqref{eq:vec_holder}.
\end{proof}

\begin{lemma}[Non-commuting binomial inversion and continuous spectral filter]
\label{lem:filter}
Under the hypotheses of Theorem~\ref{thm:finite}, define $c_t=[(1+t)(1+2t)]^{-1}$, $b = z + u^{-1}\ln c_t = z - B_t\ln 2/h$, and, for $L>0$, the spectral operators on $\mathcal{H}_{A^L B^L}$:
\begin{equation}
A_{\mathrm{good}} = \min\!\big\{\id,\ e^{hb/2} \mathcal{W}_L^{1/2}\big\}, \qquad
B_{\mathrm{bad}} = \id - A_{\mathrm{good}},
\label{eq:AB_def}
\end{equation}
where the minimum is taken in the functional calculus of $\mathcal{W}_L\succ 0$. Then $0\preceq A_{\mathrm{good}}\preceq\id$, $A_{\mathrm{good}}^2\preceq e^{hb}\mathcal{W}_L$, and, setting $B_{\mathrm{bad}}=0$ for $L=0$,
\begin{equation}
\sum_{\boldsymbol{\xi}} \Tr\!\Big[\omega_{\boldsymbol{\xi}}\big(B_{\mathrm{bad}}^2\otimes\id_E\big)\Big] \le \varepsilon_{\mathrm{ph}}.
\label{eq:filter_tail}
\end{equation}
\end{lemma}

\begin{proof}
First consider any real threshold $\tilde{b}\in\mathbb{R}$ and the sharp spectral projector $P_{<\tilde{b}}=\mathbf{1}\{\mathcal{W}_L<e^{-h\tilde{b}}\}$. For every unit vector $\ket{\psi}$ in the range of $P_{<\tilde{b}}$, $\bra{\psi}\mathcal{W}_L\ket{\psi}\le e^{-h\tilde{b}}$, so Lemma~\ref{lem:hirschman}(b) implies $\bra{\psi}e^{-u X_{\boldsymbol{\xi}}}\ket{\psi}\le (\bra{\psi}\mathcal{W}_L\ket{\psi})^t \le e^{-u\tilde{b}}$. Multiplying by $e^{u\tilde{b}}$ gives $\bra{\psi}e^{u(\tilde{b}-X_{\boldsymbol{\xi}})}\ket{\psi}\le 1$ for every unit vector $\ket{\psi}\in\operatorname{ran}(P_{<\tilde{b}})$, i.e.,
\begin{equation}
P_{<\tilde{b}}\, e^{u(\tilde{b}-X_{\boldsymbol{\xi}})}\, P_{<\tilde{b}} \preceq P_{<\tilde{b}}.
\end{equation}
Taking convex combinations with $P_{<\tilde{b}}\id P_{<\tilde{b}}=P_{<\tilde{b}}$ for any $\tilde{\lambda}\in(0,1]$ gives $P_{<\tilde{b}}[(1-\tilde{\lambda})\id+\tilde{\lambda} e^{u(\tilde{b}-X_{\boldsymbol{\xi}})}]P_{<\tilde{b}}\preceq P_{<\tilde{b}}$. For any orthogonal projector $\Pi$ and strictly positive operator $M\succ 0$, $\Pi M\Pi\preceq\Pi \iff \|M^{1/2}\Pi\|_\infty^2\le 1 \iff \|\Pi M^{1/2}\|_\infty^2\le 1 \iff \Pi\preceq M^{-1}$. Hence for all $\tilde{b}\in\mathbb{R}$ and $\tilde{\lambda}\in(0,1]$,
\begin{equation}
\mathbf{1}\{\mathcal{W}_L < e^{-h\tilde{b}}\} \preceq \Big[(1-\tilde{\lambda})\id + \tilde{\lambda} e^{u(\tilde{b}-X_{\boldsymbol{\xi}})}\Big]^{-1}.
\label{eq:proj_inv}
\end{equation}

Now examine $B_{\mathrm{bad}}=\id-\min\{\id,e^{hb/2}\mathcal{W}_L^{1/2}\}=\max\{0,\id-e^{hb/2}\mathcal{W}_L^{1/2}\}$. For every eigenvalue $\mu_W>0$ of $\mathcal{W}_L$, $[\max\{0,1-e^{hb/2}\mu_W^{1/2}\}]^2 = \int_0^1 2(1-x)\mathbf{1}\{e^{hb/2}\mu_W^{1/2}<x\}\,dx = \int_0^1 2(1-x)\mathbf{1}\{\mu_W<e^{-hb}x^2\}\,dx$. Thus
\begin{equation}
B_{\mathrm{bad}}^2 = \int_0^1 2(1-x)\,\mathbf{1}\!\big\{\mathcal{W}_L < e^{-h(b - 2\ln x/h)}\big\}\,dx.
\label{eq:B2_int}
\end{equation}
If $\lambda=1$ in Eq.~\eqref{eq:binom_tail}, choose $\tilde{\lambda}=1$ for every $x\in(0,1]$ in Eq.~\eqref{eq:proj_inv} at $\tilde{b}=b-2\ln x/h$: then $\mathbf{1}\{\mathcal{W}_L<e^{-hb}x^2\}\preceq x^{2t}e^{-u(b-X_{\boldsymbol{\xi}})}$, and integrating $\int_0^1 2(1-x)x^{2t}\,dx = \frac{2}{2t+1}-\frac{2}{2t+2}=\frac{1}{(1+t)(1+2t)}=c_t$ yields $B_{\mathrm{bad}}^2\preceq c_t e^{-u(b-X_{\boldsymbol{\xi}})}=e^{-u(z-X_{\boldsymbol{\xi}})}$. If $0<\lambda<1$, set $r_{\mathrm{odds}}=\frac{\lambda}{(1-\lambda)c_t}>0$ and choose $x$-dependent odds $\frac{\lambda_x}{1-\lambda_x}=r_{\mathrm{odds}}x^{2t}$ ($\lambda_x\in(0,1)$) at $\tilde{b}=b-2\ln x/h$ in Eq.~\eqref{eq:proj_inv}, giving
\begin{align}
\mathbf{1}\!\big\{\mathcal{W}_L < e^{-hb}x^2\big\}
&\preceq \frac{1 + r_{\mathrm{odds}}x^{2t}}{1 + r_{\mathrm{odds}}x^{2t} e^{u(b-2\ln x/h - X_{\boldsymbol{\xi}})}} \nonumber\\
&= \frac{1 + r_{\mathrm{odds}}x^{2t}}{1 + r_{\mathrm{odds}}e^{u(b-X_{\boldsymbol{\xi}})}}.
\end{align}
Integrating against $2(1-x)\,dx$ over $x\in(0,1)$ using $\int_0^1 2(1-x)\,dx=1$ and $\int_0^1 2(1-x)x^{2t}\,dx=c_t$ gives
\begin{align}
B_{\mathrm{bad}}^2
&\preceq \frac{1 + r_{\mathrm{odds}}c_t}{1 + r_{\mathrm{odds}}c_t e^{u(b-\ln c_t/u - X_{\boldsymbol{\xi}})}} \nonumber\\
&= \Big[(1-\lambda)\id + \lambda e^{u(z-X_{\boldsymbol{\xi}})}\Big]^{-1},
\end{align}
since $r_{\mathrm{odds}}c_t=\lambda/(1-\lambda)$ and $b-\ln c_t/u=z$. Because $x\mapsto [(1-\lambda)+\lambda e^{u(z-x)}]^{-1}$ is strictly increasing in $x$, applying Lemma~\ref{lem:binom} and Eq.~\eqref{eq:binom_tail} proves Eq.~\eqref{eq:filter_tail}, while $A_{\mathrm{good}}^2\preceq e^{hb}\mathcal{W}_L$ holds from $\min\{1,s\}^2\le s^2$.
\end{proof}

\begin{lemma}[Positive-length cap and variable-length Hermitian cross-term privacy amplification]
\label{lem:pa}
Under Lemmas~\ref{lem:binom}--\ref{lem:filter} and Eqs.~\eqref{eq:d_cap}--\eqref{eq:key_length}, AOPE-SCS as defined in Sec.~\ref{sec:protocol} satisfies $\Delta(\rho_{K_A K_B\Omega E},\rho^{\mathrm{ideal}}_{K_A K_B\Omega E})\le \varepsilon_{\mathrm{ph}}+\varepsilon_{\mathrm{pa}}+2^{1-\ell_{\mathrm{ver}}}$.
\end{lemma}

\begin{proof}
\emph{Step 1 (Correctness reduction).} Modify the physical protocol into an auxiliary state $\widetilde{\rho}_{K_A K_B\Omega E}$ that aborts (outputs $\ell=0$) whenever $\hat{\mathbf{A}}\neq\mathbf{A}$ even if the verification tag collided. For each pair of distinct strings fixed before verification, the collision probability over $R_{\mathrm{ver}}$ is at most $2^{-\ell_{\mathrm{ver}}}$. Averaging over the prior data bounds the joint probability $p_{\mathrm{err}}=\Pr(\hat{\mathbf{A}}\neq\mathbf{A}\ \text{and verification passes})\le 2^{-\ell_{\mathrm{ver}}}$. Thus $\Delta(\rho,\widetilde{\rho})\le p_{\mathrm{err}}$ and $\Delta(\rho,\rho^{\mathrm{ideal}})\le \Delta(\widetilde{\rho},\widetilde{\rho}^{\mathrm{ideal}})+2p_{\mathrm{err}}\le \Delta(\widetilde{\rho},\widetilde{\rho}^{\mathrm{ideal}})+2^{1-\ell_{\mathrm{ver}}}$ (coupling the abort branch directly tightens $+2p_{\mathrm{err}}$ to $+p_{\mathrm{err}}\le 2^{-\ell_{\mathrm{ver}}}$, while Eq.~\eqref{eq:eps_joint} retains $2^{1-\ell_{\mathrm{ver}}}$ ($\simeq1.819\times10^{-12}$ for 40 bits) for budget parity with Refs.~\cite{jiang,shan}). On $\widetilde{\rho}$, $K_B=K_A$ holds identically whenever $\ell>0$, and the realized joint counts $\mathbf{n}(\mathbf{A},\mathbf{B})$ computed by Bob using $\hat{\mathbf{A}}=\mathbf{A}$ equal the true counts of $(\mathbf{A},\mathbf{B})$.

\emph{Step 2 (Number of positive output lengths).} Fix Charlie's announcement $\boldsymbol{\xi}$ with $L>\lambda_{\mathrm{EC}}$ and the verification seed $R_{\mathrm{ver}}$. Apart from the independent privacy-amplification seed, the remaining public record $j=(s_{\mathrm{EC}},s_{\mathrm{ver}},\ell_j)$ consists of the $\lambda_{\mathrm{EC}}$-bit syndrome, the $\ell_{\mathrm{ver}}$-bit verification tag, and the announced net integer length $\ell_j$. Let us verify that $\ell_j$ takes at most $d$ positive integer values under Eq.~\eqref{eq:d_cap}. Denote the unfloored net expression by $\widetilde{\ell}(\mathbf{n})=H_{\mathrm{priv}}(T_{\mathrm{sc}}(\mathbf{n}),L)-\lambda_{\mathrm{EC}}-\ell_{\mathrm{ver}}-C_{\mathrm{PA}}-\log_2 d \le A_{\max}-\log_2 d$. If $d=L$, the length cap gives at most $d$ positive lengths. Now suppose $d<L$. If $\delta_{\mathrm{step}}=1$, Eq.~\eqref{eq:d_cap} gives
\[
 0\le\ell\le\max\{0,\lfloor A_{\max}-\log_2 d\rfloor\}\le d.
\]
No symmetry is required here. If $\delta_{\mathrm{step}}>1$, the PC scores are symmetric and $T_{\mathrm{sc}}=(L-M)f_C+M f_E$ is affine in the integer error count $M$. Ordering $M$ away from the score-maximizing endpoint ($M=0$ when $f_C>f_E$, $M=L$ when $f_E>f_C$) decreases $\widetilde{\ell}$ by $\delta_{\mathrm{step}}$ at each integer step, so the $(d+1)$-th integer count already satisfies $\widetilde{\ell}\le A_{\max}-\log_2 d - d\delta_{\mathrm{step}} < 1$, giving $\lfloor\widetilde{\ell}\rfloor\le 0$. Thus at fixed $\boldsymbol{\xi}$ and verification seed, the number of public transcripts $j$ with $\ell_j>0$ satisfies $N_+ \le 2^{\lambda_{\mathrm{EC}}+\ell_{\mathrm{ver}}} d$.

\emph{Step 3 (Good-component collision bound without min-entropy smoothing).} Fix $\boldsymbol{\xi}$ with $L>\lambda_{\mathrm{EC}}$ and $\Tr(\omega_{\boldsymbol{\xi}})>0$ and fix the verification hash seed; let $\ket{\psi}\in\mathcal{H}_{A^L B^L E}\otimes\mathcal{H}_{\mathrm{pur}}$ be a normalized purification of $\widehat{\omega}_{\boldsymbol{\xi}}=\omega_{\boldsymbol{\xi}}/\Tr(\omega_{\boldsymbol{\xi}})$, with Eve marginal $\omega_E=\Tr_{A^L B^L\mathrm{pur}}\prj{\psi}$. Decompose $\ket{\psi}=\ket{\psi_g}+\ket{\psi_b}$ via Lemma~\ref{lem:filter}, where $\ket{\psi_g}=(A_{\mathrm{good}}\otimes\id)\ket{\psi}$, $\ket{\psi_b}=(B_{\mathrm{bad}}\otimes\id)\ket{\psi}$, and $q_{\boldsymbol{\xi}}=\|\psi_b\|^2=\Tr[\widehat{\omega}_{\boldsymbol{\xi}}(B_{\mathrm{bad}}^2\otimes\id_E)]$.

For each public transcript $j=(s_{\mathrm{EC}},s_{\mathrm{ver}},\ell_j)$ with $\ell_j>0$ and each Alice string $\mathbf{a}\in\{0,1\}^L$, let $\Pi_{j,\mathbf{a}}$ be the computational-basis projector onto joint strings $(\mathbf{a},\mathbf{b})$ compatible with transcript $j$ (with $\hat{\mathbf{A}}(\mathbf{b},\boldsymbol{\xi},s_{\mathrm{EC}})=\mathbf{a}$). Every joint string $(\mathbf{a},\mathbf{b})$ in the support of $\Pi_{j,\mathbf{a}}$ produces $\ell(\mathbf{n}(\mathbf{a},\mathbf{b}))=\ell_j>0$, so by Eq.~\eqref{eq:key_length} its score satisfies $H_{\mathrm{priv}}(T_{\mathrm{sc}}(\mathbf{n}(\mathbf{a},\mathbf{b})),L)\ge \ell_j+\lambda_{\mathrm{EC}}+\ell_{\mathrm{ver}}+C_{\mathrm{PA}}+\log_2 d \equiv F_j$. Recalling $e^{hb}=e^{hz}c_t^{1/t}=e^{hz}2^{-B_t}$ and $\Pi_{j,\mathbf{a}}\preceq\prj{\mathbf{a}}_{A^L}\otimes\id_{B^L}$, Lemma~\ref{lem:hirschman}(a) and $A_{\mathrm{good}}^2\preceq e^{hb}\mathcal{W}_L$ yield
\begin{align}
\Pi_{j,\mathbf{a}} A_{\mathrm{good}}^2 \Pi_{j,\mathbf{a}}
&\preceq e^{hb} \Pi_{j,\mathbf{a}} \mathcal{W}_L \Pi_{j,\mathbf{a}}
= e^{hb} \Pi_{j,\mathbf{a}} \mathcal{Z}_{A^L}(\mathcal{W}_L) \Pi_{j,\mathbf{a}} \nonumber\\
&\preceq e^{hb} \kappa^L \Pi_{j,\mathbf{a}} D_L^{-1} \Pi_{j,\mathbf{a}} \nonumber\\
&\preceq 2^{-F_j} \Pi_{j,\mathbf{a}},
\label{eq:Pija_bound}
\end{align}
because on each $(\mathbf{a},\mathbf{b})\in\operatorname{supp}(\Pi_{j,\mathbf{a}})$, $e^{hb}\kappa^L e^{-T_{\mathrm{sc}}(\mathbf{n}(\mathbf{a},\mathbf{b}))}=2^{-B_t}\exp[hz+L\ln\kappa-T_{\mathrm{sc}}]=2^{-H_{\mathrm{priv}}(T_{\mathrm{sc}},L)}\le 2^{-F_j}$.

Now pass $\ket{\psi_g}$ and $\ket{\psi_b}$ through the isometric classical-readout map of $(j,\mathbf{a})$, reshaping each branch amplitude as an operator $U_{j,\mathbf{a}},V_{j,\mathbf{a}}:\mathcal{H}_{\mathrm{rest}}\to\mathcal{H}_E$ (rows on $\mathcal{H}_E$, columns on the traced-out registers $\mathcal{H}_{\mathrm{rest}}$) so that the unnormalized Eve block for $(j,\mathbf{a})$ on $\ket{\psi}=\ket{\psi_g}+\ket{\psi_b}$ is
\begin{align}
\tau_{E,j,\mathbf{a}}
&= (U_{j,\mathbf{a}}+V_{j,\mathbf{a}})(U_{j,\mathbf{a}}+V_{j,\mathbf{a}})^\dagger \nonumber\\
&= \frac{1}{2}\big(Z_{j,\mathbf{a}} + Z_{j,\mathbf{a}}^\dagger\big) + V_{j,\mathbf{a}}V_{j,\mathbf{a}}^\dagger,
\label{eq:herm_split}
\end{align}
where $W_{j,\mathbf{a}}=U_{j,\mathbf{a}}+2V_{j,\mathbf{a}}$ and $Z_{j,\mathbf{a}}=W_{j,\mathbf{a}}U_{j,\mathbf{a}}^\dagger$~\cite{rt,trt}. Because $\|A_{\mathrm{good}}\Pi_{j,\mathbf{a}}A_{\mathrm{good}}\|_\infty=\|\Pi_{j,\mathbf{a}}A_{\mathrm{good}}^2\Pi_{j,\mathbf{a}}\|_\infty\le 2^{-F_j}$ by Eq.~\eqref{eq:Pija_bound} and $U_{j,\mathbf{a}}$ is the $(j,\mathbf{a})$ readout block of $\ket{\psi_g}=(A_{\mathrm{good}}\otimes\id_E)\ket{\psi}$, for every $\ket{e}\in\mathcal{H}_E$ we have
\begin{align}
\|U_{j,\mathbf{a}}^\dagger\ket{e}\|^2
&= \bra{\psi}\big(A_{\mathrm{good}}\Pi_{j,\mathbf{a}}A_{\mathrm{good}}\otimes\prj{e}_E\big)\ket{\psi} \nonumber\\
&\le \|A_{\mathrm{good}}\Pi_{j,\mathbf{a}}A_{\mathrm{good}}\|_\infty\, \bra{\psi}(\id\otimes\prj{e}_E)\ket{\psi} \nonumber\\
&\le 2^{-F_j} \bra{e}\omega_E\ket{e}.
\end{align}
Thus $U_{j,\mathbf{a}}U_{j,\mathbf{a}}^\dagger \preceq 2^{-F_j}\omega_E$ (supported inside $\operatorname{supp}\omega_E$). Defining $s_j = \sum_{\mathbf{a}\in\{0,1\}^L}\|Z_{j,\mathbf{a}}\omega_E^{-1/2}\|_2^2$ (with $\omega_E^{-1/2}$ pseudoinverted on $\operatorname{supp}\omega_E$), we obtain
\begin{align}
\sum_{j:\ell_j>0} 2^{F_j} s_j
&= \sum_{j:\ell_j>0}\sum_{\mathbf{a}} 2^{F_j} \Tr\!\Big(W_{j,\mathbf{a}}^\dagger W_{j,\mathbf{a}} U_{j,\mathbf{a}}^\dagger\omega_E^{-1}U_{j,\mathbf{a}}\Big) \nonumber\\
&\le \sum_{\substack{j,\mathbf{a}\\ \ell_j>0}} \|W_{j,\mathbf{a}}\|_2^2
\le \|(A_{\mathrm{good}}+2B_{\mathrm{bad}})\ket{\psi}\|^2 \nonumber\\
&= \|(\id+B_{\mathrm{bad}})\ket{\psi}\|^2
\le \big(1 + \sqrt{q_{\boldsymbol{\xi}}}\big)^2,
\label{eq:sj_sum}
\end{align}
since $U_{j,\mathbf{a}}^\dagger\omega_E^{-1}U_{j,\mathbf{a}}\preceq 2^{-F_j}\id_{\mathrm{rest}}$ and $A_{\mathrm{good}}+2B_{\mathrm{bad}}=\id+B_{\mathrm{bad}}$. The second inequality uses $\sum_{j:\ell_j>0}\sum_{\mathbf{a}}\Pi_{j,\mathbf{a}}\preceq\id$, since the accepted readout branches are orthogonal and omit aborts.

\emph{Step 4 (Linear truncated Toeplitz hashing and aggregation).} Let the independent public seed $R_{\mathrm{PA}}$ specify a uniformly random binary Toeplitz matrix of dimensions $L\times L$, and for any announced length $\ell_j\in\{1,\dots,L\}$ let $h_{\ell_j}:\{0,1\}^L\to\{0,1\}^{\ell_j}$ denote multiplication by its first $\ell_j$ rows~\cite{krawczyk1994}. Because a random binary Toeplitz matrix maps every nonzero vector $\mathbf{a}\oplus\mathbf{a}'\neq\mathbf{0}$ uniformly onto $\{0,1\}^{\ell_j}$, $\Pr_h[h_{\ell_j}(\mathbf{a})=h_{\ell_j}(\mathbf{a}')]=2^{-\ell_j}$ for all $\mathbf{a}\neq\mathbf{a}'$. Writing $\delta_h(\mathbf{a},y)=\mathbf{1}\{h_{\ell_j}(\mathbf{a})=y\}-2^{-\ell_j}$, note that for every realization of $h$ and every pair $\mathbf{a},\mathbf{a}'\in\{0,1\}^L$, summing over $y\in\{0,1\}^{\ell_j}$ gives $\sum_y \delta_h(\mathbf{a},y)\delta_h(\mathbf{a}',y)=\mathbf{1}\{h_{\ell_j}(\mathbf{a})=h_{\ell_j}(\mathbf{a}')\}-2^{-\ell_j}$, whose expectation over $h$ is $\E_h[\sum_y\delta_h(\mathbf{a},y)\delta_h(\mathbf{a}',y)]=\delta_{\mathbf{a},\mathbf{a}'}(1-2^{-\ell_j})$ without requiring per-output uniformity at $\mathbf{a}=\mathbf{0}$. Write $\Delta_{\boldsymbol{\xi}}$ for the auxiliary trace distance at fixed announcement and seeds, retaining the acceptance weight within that block. For $W=\sum_{\mathbf a}\delta_h(\mathbf a,y)Z_{j,\mathbf a}$, the support bound on $U_{j,\mathbf a}$ gives $W|_{\ker\omega_E}=0$. Using Eq.~\eqref{eq:herm_split}, $\sum_{j,\mathbf{a},y}|\delta_h(\mathbf{a},y)|\Tr(V_{j,\mathbf{a}}V_{j,\mathbf{a}}^\dagger)=\sum_{j,\mathbf{a}}2(1-2^{-\ell_j})\Tr(V_{j,\mathbf{a}}V_{j,\mathbf{a}}^\dagger)\le 2q_{\boldsymbol{\xi}}$ (so $\frac{1}{2}\|\cdot\|_1$ contributes at most $q_{\boldsymbol{\xi}}$), and $\|\operatorname{Re}W\|_1\le\|W\|_1\le\|W\omega_E^{-1/2}\|_2\sqrt{\Tr\omega_E}=\|W\omega_E^{-1/2}\|_2$, applying Cauchy--Schwarz over $y\in\{0,1\}^{\ell_j}$ before taking $\E_h$ and then over $j$ gives
\begin{align}
&\E_h\big[\Delta_{\boldsymbol{\xi}}\big] \nonumber\\
&\le q_{\boldsymbol{\xi}} + \frac{1}{2}\sum_{j:\ell_j>0}\E_h\sum_{y} \bigg\|\sum_{\mathbf{a}}\delta_h(\mathbf{a},y)Z_{j,\mathbf{a}}\omega_E^{-1/2}\bigg\|_2 \nonumber\\
&\le q_{\boldsymbol{\xi}} + \frac{1}{2}\sum_{j:\ell_j>0} \sqrt{2^{\ell_j}\E_h\sum_{y}\bigg\|\sum_{\mathbf{a}}\delta_h(\mathbf{a},y)Z_{j,\mathbf{a}}\omega_E^{-1/2}\bigg\|_2^2} \nonumber\\
&= q_{\boldsymbol{\xi}} + \frac{1}{2}\sum_{j:\ell_j>0} \sqrt{(2^{\ell_j}-1)s_j} \nonumber\\
&\le q_{\boldsymbol{\xi}} + \frac{1}{2}\sqrt{\sum_{j:\ell_j>0} 2^{F_j}s_j}\,\sqrt{\sum_{j:\ell_j>0} 2^{\ell_j-F_j}} \nonumber\\
&\le q_{\boldsymbol{\xi}} + \frac{1}{2}\big(1+\sqrt{q_{\boldsymbol{\xi}}}\big)\sqrt{N_+ 2^{-\lambda_{\mathrm{EC}}-\ell_{\mathrm{ver}}-\log_2 d - C_{\mathrm{PA}}}}.
\end{align}
Let $p_{\boldsymbol{\xi}}=\Tr(\omega_{\boldsymbol{\xi}})$. The public records form orthogonal classical blocks, so
\[
 \Delta(\widetilde{\rho},\widetilde{\rho}^{\mathrm{ideal}})
 =\sum_{\boldsymbol{\xi}}p_{\boldsymbol{\xi}}\,
 \E_{R_{\mathrm{ver}},R_{\mathrm{PA}}\mid\boldsymbol{\xi}}
 [\Delta_{\boldsymbol{\xi}}].
\]
Unused seeds may be sampled independently on aborted branches, which contribute zero. The preceding bound after averaging over $R_{\mathrm{PA}}$ holds for each $R_{\mathrm{ver}}$. Set $q_{\boldsymbol{\xi}}=0$ for $L=0$ or $\lambda_{\mathrm{EC}}\ge L$. Lemma~\ref{lem:filter} gives $\E_{\boldsymbol{\xi}}[q_{\boldsymbol{\xi}}]\le\varepsilon_{\mathrm{ph}}$, so Jensen's inequality gives $\E_{\boldsymbol{\xi}}[\sqrt{q_{\boldsymbol{\xi}}}]\le\sqrt{\varepsilon_{\mathrm{ph}}}$. Using $N_+\le 2^{\lambda_{\mathrm{EC}}+\ell_{\mathrm{ver}}}d$ and Eq.~\eqref{eq:Bt_CPA}, we obtain
\begin{align*}
 \Delta(\widetilde{\rho},\widetilde{\rho}^{\mathrm{ideal}})
 &\le\varepsilon_{\mathrm{ph}}+
 \tfrac12(1+\sqrt{\varepsilon_{\mathrm{ph}}})\,2^{-C_{\mathrm{PA}}/2}\\
 &=\varepsilon_{\mathrm{ph}}+\varepsilon_{\mathrm{pa}}.
\end{align*}
Adding the $2^{1-\ell_{\mathrm{ver}}}$ correctness term from Step~1 completes the proof of Theorem~\ref{thm:finite}.
\end{proof}

\section{Proofs of Collective-Attack Gram Benchmark and Conditional Asymptotic Optimality}
\label{app:gram}

\subsection{Proof of Proposition~\ref{prop:gram}}
Given any $\{Y_c\}_{c\in\mathcal{C}_{\mathrm{keep}}}\in\mathcal{F}(G,\mathcal{D}_{\mathrm{obs}})$, set $Y_\varnothing = G - \sum_{c\in\mathcal{C}_{\mathrm{keep}}}U_c^\dagger Y_c U_c \succeq 0$ and $U_\varnothing=\id$. Perform a Gram factorization $U_c^\dagger Y_c U_c = [\braket{u_{c,ij}|u_{c,i'j'}}]_{ij,i'j'}$ for each $c\in\mathcal{C}_{\mathrm{keep}}\cup\{\varnothing\}$ with vectors $\ket{u_{c,ij}}\in\mathcal{H}_{E'}$. Defining $\ket{\Upsilon_{ij}}=\sum_{c\in\mathcal{C}_{\mathrm{keep}}\cup\{\varnothing\}}\ket{c}_C\otimes\ket{u_{c,ij}}_{E'}/\sqrt{\pi_{ij}}$, we have
\begin{equation}
\sqrt{\pi_{ij}\pi_{i'j'}}\braket{\Upsilon_{ij}|\Upsilon_{i'j'}} = \sum_{c} (U_c^\dagger Y_c U_c)_{ij,i'j'} = G_{ij,i'j'},
\end{equation}
which matches the virtual-source inner-product matrix $\sqrt{\pi_{ij}\pi_{i'j'}}\braket{\varphi_{Ai}\varphi_{Bj}|\varphi_{Ai'}\varphi_{Bj'}}$ (with real entries; under the standard transpose convention between virtual-source inner products and reduced label states, complex entries simply take complex conjugates). Hence $\ket{\varphi_{Ai}}\otimes\ket{\varphi_{Bj}}\mapsto\ket{\Upsilon_{ij}}$ defines an isometric collective-attack channel for Eve that reproduces $\mathcal{D}_{\mathrm{obs}}$ on $\mathcal{C}_{\mathrm{keep}}$.

On a retained branch $c$ of probability $p(c)=\Tr Y_c>0$, first keep both labels coherent and apply the permutation $U_c$. With the inner-product convention above, the unnormalized reduced label matrix is $Y_c^{\mathsf T}$. Its nonzero spectrum equals that of Eve's branch state. Projecting Alice's label onto $a$ gives the same spectral correspondence for the $a$th diagonal block of $\ZA(Y_c)$. Transposition preserves these spectra. Let $\hat\sigma_{E',c}$ and $\hat\sigma_{E',c,a}$ denote Eve's normalized states before and after conditioning on $a$, omitting terms of zero weight. Measuring Alice's label and writing $S_{\mathrm{vN}}(\rho)=-\Tr(\rho\log_2\rho)$ gives
\begin{align}
\mathcal{C}(Y_c)
&= S_{\mathrm{vN}}\!\big(\ZA(Y_c)\big) - S_{\mathrm{vN}}(Y_c) \nonumber\\
&= p(c)\bigg[H(A|c) - S_{\mathrm{vN}}(\hat{\sigma}_{E',c}) \nonumber\\
&\qquad\quad + \sum_{a=0,1} p(a|c)S_{\mathrm{vN}}(\hat{\sigma}_{E',c,a})\bigg] \nonumber\\
&= p(c)\, H(A|E',c).
\end{align}
Summing over $c\in\mathcal{C}_{\mathrm{keep}}$ gives $\sum_{c\in\mathcal{C}_{\mathrm{keep}}}\mathcal{C}(Y_c)=q\,H(A|E',C,\mathrm{keep})$.

\emph{Reduction of the two PC ports.}
In retained coordinates put $V=\id_A\otimes X_B$, $J=X_A\otimes X_B$, $Y=Y_++Y_-$ and $E_b=\prj{01}+\prj{10}$. The two observed totals are $\Tr Y=q$ and $\Tr(E_bY)=e_{\rm tot}$, both per emitted pair. The source constraint in Eq.~\eqref{eq:gram_feasible} reads $Y_++VY_-V\preceq G$. Exchanging the two retained blocks conjugates the left-hand side by $V$ and preserves the totals. Since $VGV=G$, averaging the pair with its exchange gives a feasible pair $(Y/2,Y/2)$. Convexity~\cite{liebruskai1973,lindblad1974} and positive homogeneity give
\[
  2\mathcal C(Y/2)=\mathcal C(Y)
  \le \mathcal C(Y_+)+\mathcal C(Y_-).
\]
Conversely, any $Y\succeq0$ with the two totals and
\[
  \mathcal P_V(Y):=\tfrac12(Y+VYV)\preceq G
\]
lifts to the feasible pair $(Y/2,Y/2)$ with the same objective. Thus the PC minimum equals the minimum of $\mathcal C(Y)$ under this averaged source constraint. Since $J$ commutes with $V$ and preserves $G$, $E_b$, and the Alice pinching up to conjugation, averaging $Y$ with $JYJ$ gives the symmetric diagonal stated in Sec.~\ref{sec:gram_primal}. Only the two totals are needed in the minimization.

\emph{Operational converse.}
The feasible set is compact and $\mathcal C$ is continuous, so fix a minimizer in Eq.~\eqref{eq:H_star} and use its finite-dimensional i.i.d.\ realization above. Let $X$ be Alice's raw bit on a retained round and the fixed symbol $\perp$ otherwise. With $D_0=CE'$, the entropy identity gives $H(X|D_0)=H_*$ in bits per emitted pair. A guarantee against coherent attacks must hold on this source in particular.

For the fixed raw-key map, let $T$ contain all additional public classical data, including the length, abort flag, and seeds. Alice's output is a function of $(X^N,T)$, and tracing out $T$ leaves the original i.i.d.\ marginal on $X^ND_0^N$. We first bound any deterministic number $m_N$ of secret bits obtainable with probability tending to one on this source. Assume a fixed secrecy error $\varepsilon_{\rm sec}<1/2$ measured with the original branch weights, and count an abort as length zero.

Put $p_N=\Pr[\ell_N<m_N]$. On long branches retain the first $m_N$ bits, and on short branches output $0^{m_N}$. For the resulting fixed-length string $W$ and the uniform state $\tau_{m_N}$, contractivity under truncation and the direct sum over public records give
\[
 \Delta(\rho_{WD_0^NT},\tau_{m_N}\otimes\rho_{D_0^NT})
 \le \varepsilon_{\rm sec}+p_N .
\]
Indeed, short branches contribute at most their total weight. If $p_N\to0$, fix $\sqrt{2\varepsilon_{\rm sec}}<\alpha<1$. The ideal state is then within purified distance $\alpha$ for all sufficiently large $N$, since this distance is at most $\sqrt{2\Delta}$. Copy the classical $T$ to $T'$. Monotonicity of smooth min-entropy under functions of classical registers~\cite{tomamichel2016} gives
\begin{align*}
 m_N &\le H_{\min}^{\alpha}(W|D_0^NT)\\
     &\le H_{\min}^{\alpha}(X^NT'|D_0^NT)\\
     &\le H_{\min}^{\alpha}(X^N|D_0^N).
\end{align*}
For the last inequality, project a smoothing candidate and its operator upper bound onto $T'=T$ and trace out both copies. This completely positive trace-nonincreasing map preserves the original marginal of the reference state and contracts purified distance. It maps $2^{-r}\id_{X^NT'}\otimes\sigma_{D_0^NT}$ to $2^{-r}\id_{X^N}\otimes\Tr_T\sigma_{D_0^NT}$, so the same $r$ remains feasible. The converse part of the quantum asymptotic equipartition property at fixed $\alpha$~\cite{tcr2009,tomamichel2016} now yields $\limsup_N m_N/N\le H_*$. The argument holds on every subsequence along which $p_N\to0$.

\emph{Application to the untruncated privacy score.}
We next justify the connection to Eq.~\eqref{eq:H_priv}, since the physical length in Eq.~\eqref{eq:key_length} is capped by $L$. Take $q>0$ and fixed $\varepsilon_{\rm sec}=\varepsilon_{\rm ph}+\varepsilon_{\rm pa}<1/2$. For each $N$ use offline parameters satisfying Eqs.~\eqref{eq:single_round} and~\eqref{eq:binom_tail}. Suppose the effective coefficients $(f_{ij,N}-\ln\kappa_N)/\ln2$ are uniformly bounded, as for the choices in Theorem~\ref{thm:opt}. The relevant frequencies are the four counts divided by $N$ for IC and $(L-M,M)/N$ for symmetric PC.

If a sequence approaching the specified frequencies has $\limsup_N H_{\rm priv}/N>H_*$, choose $\delta>0$ and a subsequence on which $H_{\rm priv}/N>H_*+3\delta$. At each such $N$, compare the score on this sequence with the score on the random counts of the minimizing source. The normalized scores are affine in the frequencies with the same intercept and bounded slopes. The law of large numbers therefore gives $H_{\rm priv}/N>H_*+2\delta$ with probability tending to one along the same subsequence.

Set $m=\lfloor N(H_*+\delta)\rfloor$. On the true joint labels define the event
\[
  J_m=\{L>0,\ H_{\rm priv}\ge m+C_{\rm PA}\}.
\]
It has probability $1-o(1)$ on this subsequence. Consider an auxiliary readout that records this flag and an independent public seed, and hashes Alice's retained bits to $m$ bits on $J_m$ only. The flag partitions the joint data in the proof. Neither party needs to compute it locally, and no decoding or verification is assumed. Given the flag and seed, the output is a function of $X^N$, which specifies the retained positions. Forgetting the flag and seed restores the i.i.d.\ marginal.

To bound the secrecy error of this readout, fix $\boldsymbol\xi$ with $L>0$. There is at most one positive-length record $j$. Let $\Pi_{j,\mathbf a}$ project onto all pairs $(\mathbf a,\mathbf b)$ in $J_m$ for this $\mathbf a$. Its support lies in a single Alice block and every contributing score is at least $F_j=m+C_{\rm PA}$. Thus the argument of Eq.~\eqref{eq:Pija_bound} gives
\[
 \Pi_{j,\mathbf a}A_{\rm good}^2\Pi_{j,\mathbf a}
 \preceq 2^{-F_j}\Pi_{j,\mathbf a}.
\]
Since $\sum_{\mathbf a}\Pi_{j,\mathbf a}\preceq\id$, the full squared norm in Eq.~\eqref{eq:sj_sum} upper bounds the sum over accepted terms. The bad terms likewise have total squared norm at most $q_{\boldsymbol\xi}$.

Use the first $L$ columns of a uniform binary $m\times N$ Toeplitz matrix. Every nonzero input difference maps uniformly to $m$ bits, even for $m>L$. Indeed, in row $r$ the first nonzero input position $c$ contributes the fresh diagonal seed bit indexed by $r-c$, while all other contributing indices are smaller. This rectangular hash is used only for the auxiliary readout. The physical protocol keeps its length cap.

The second-moment calculation in Step~4 of Lemma~\ref{lem:pa}, using Eq.~\eqref{eq:herm_split} and the single factor $2^{m-F_j}=2^{-C_{\rm PA}}$, bounds the seed-averaged, subnormalized secrecy distance at fixed $\boldsymbol\xi$ by
\[
 q_{\boldsymbol\xi}+
 \tfrac12(1+\sqrt{q_{\boldsymbol\xi}})\,2^{-C_{\rm PA}/2}.
\]
Empty records contribute zero. Averaging with weights $\Tr\omega_{\boldsymbol\xi}$ and using Jensen's inequality and Eqs.~\eqref{eq:filter_tail} and~\eqref{eq:Bt_CPA} gives at most $\varepsilon_{\rm sec}$. Applying the fixed-length argument with short-branch probability $\Pr[J_m^c]=o(1)$ yields $H_*+\delta\le H_*$, a contradiction. This proves the claimed score bound without conditioning the i.i.d.\ source on $J_m$. Subtracting the stipulated one-way reconciliation cost gives the benchmark in Eq.~\eqref{eq:R_gram}. \qed

\subsection{Proofs of Theorems~\ref{thm:rank1} and \ref{thm:opt}}

\begin{proof}[Proof of Theorem~\ref{thm:rank1}]
Under Slater's strict interior feasibility condition on the convex program~\eqref{eq:H_star} ($\mathcal{C}$ is finite and continuous on the positive semidefinite cone), strong Lagrangian duality holds and an optimal primal solution $\{Y_c^*\}_{c\in\mathcal{C}_{\mathrm{keep}}}$ together with an optimal dual multiplier $H^*\succeq 0$ for the LMI $\sum_{c\in\mathcal{C}_{\mathrm{keep}}}U_c^\dagger Y_c U_c \preceq G$ exist. Complementary slackness requires $\Tr(H^* Y_\varnothing^*)=0$ for $Y_\varnothing^*=G-\sum_{c\in\mathcal{C}_{\mathrm{keep}}}U_c^\dagger Y_c^* U_c\succeq 0$. Because both $H^*$ and $Y_\varnothing^*$ are positive semidefinite, $\Tr(H^* Y_\varnothing^*)=0 \implies H^* Y_\varnothing^* = 0$, so $\operatorname{ran}(H^*)\subseteq\ker(Y_\varnothing^*)$. Suppose for contradiction that $\operatorname{rank}(H^*)\ge r+1$ (with $r=1$ for Eq.~\eqref{eq:rank1_cond}). Let $\Pi_{r+1}$ be the rank-$(r+1)$ orthogonal projector onto an $(r+1)$-dimensional subspace of $\operatorname{ran}(H^*)\subseteq\ker(Y_\varnothing^*)$. Then $\Pi_{r+1} Y_\varnothing^* \Pi_{r+1}=0$, meaning $\Pi_{r+1}(\sum_{c\in\mathcal{C}_{\mathrm{keep}}}U_c^\dagger Y_c^* U_c)\Pi_{r+1}=\Pi_{r+1}G\Pi_{r+1}$. Taking traces and using $\Pi_{r+1}\preceq\id_4$ together with Ky Fan's minimum-eigenvalue sum theorem~\cite{kyfan1949} yields
\begin{equation}
q = \Tr\sum_{c\in\mathcal{C}_{\mathrm{keep}}}U_c^\dagger Y_c^* U_c
\ge \Tr\!\big(\Pi_{r+1} G\big) \ge \sum_{k=1}^{r+1}\gamma_k,
\end{equation}
contradicting $q<\sum_{k=1}^{r+1}\gamma_k$. Hence $\operatorname{rank}(H^*)\le r$, and in particular $\operatorname{rank}(H^*)\le 1$ whenever $q<\gamma_1+\gamma_2$.
\end{proof}

\begin{proof}[Proof of Theorem~\ref{thm:opt}]
We first establish the asymptotic ($t\downarrow 0$) dual witness inequality and its attainment of $H_*$ via Lieb's trace concavity theorem~\cite{lieb1973,tropp2012}, and then take the $N\to\infty$ limit of Theorem~\ref{thm:finite}. Throughout the proof, $Y$ denotes the retained block in IC and the sum of the two blocks in retained coordinates in PC. In both cases $\Tr Y=q$.

\emph{Step 1 (Lieb-concavity asymptotic witness).} Let $S=\ZA(S)\succ 0$, $F$ be compatible with the linear statistics constraints ($\Tr(YF)$ fixed by $\mathcal{D}_{\mathrm{obs}}$), $H\succeq 0$, and $R_0=\exp(\ln S + F - H)$. Suppose $\ZA(R_0)\preceq\kappa S$. By Lieb's concavity theorem~\cite{lieb1973,tropp2012}, the map $\mathcal{T}\ni T\mapsto \Lambda(T)=\Tr\exp(\ln T + F - H)$ is concave on the set $\mathcal{T}=\{T\succ 0 : \ZA(T)=T,\ \Tr T=1\}$ and positively homogeneous of degree~$1$ on $\{T\succ 0:\ZA(T)=T\}$. Its Fr\'echet derivative at $S$ along $T\in\mathcal{T}$ is
\begin{align}
D\Lambda_S[T] &= \Tr\!\big(R_0\, D\ln_S[T]\big)
= \Tr\!\big(\ZA(R_0)\, D\ln_S[T]\big) \nonumber\\
&\le \kappa \Tr\!\big(S\, D\ln_S[T]\big) = \kappa \Tr(T) = \kappa,
\end{align}
because $D\ln_S[T]=\int_0^\infty (S+x\id)^{-1}T(S+x\id)^{-1}\,dx \succeq 0$ preserves Alice-block diagonality and satisfies $D\ln_S[S]=\id$. Concavity and degree-$1$ homogeneity imply $\Lambda(T)\le D\Lambda_S[T]\le\kappa$ for all $T\in\mathcal{T}$. For any $Y\succeq 0$ with $\Tr Y=q>0$, set $\tau=Y/q$ and $T_\epsilon=(1-\epsilon)\ZA(\tau)+\epsilon\id_4/4\in\mathcal{T}$ ($\epsilon\downarrow 0$). Applying the Gibbs variational inequality $D_{\mathrm{nat}}(\tau\Vert e^K/\Tr e^K)\ge 0$, i.e., $\Tr(\tau\ln\tau)-\Tr(\tau K)+\ln\Tr e^K\ge 0$ with $K=\ln T_\epsilon + F - H$, and letting $\epsilon\downarrow 0$ yields
\begin{align}
\mathcal{C}(Y)\ln 2 &= q\big[\Tr(\tau\ln\tau)-\Tr(\ZA(\tau)\ln\ZA(\tau))\big] \nonumber\\
&\ge \Tr(YF) - \Tr(YH) - q\ln\kappa.
\label{eq:lieb_lower}
\end{align}

\emph{Step 2 (Dual value and choice of source multiplier).}
Write $\mathcal P$ for the identity map in IC and for $\mathcal P_V$ in PC. In both cases the reduced source constraint is $\mathcal P(Y)\preceq G$. For IC, $F=\operatorname{diag}(\mathbf f)$ pairs with the four observed frequencies. For PC take $F=f_C(\id-E_b)+f_EE_b$ and write $\mathbf d_{\rm obs}\cdot\mathbf f=(q-e_{\rm tot})f_C+e_{\rm tot}f_E$. Retain the redundant constraint $\Tr Y=q$ in the inner minimization. Since $\mathcal P$ is self-adjoint for the trace pairing, the Lagrangian in natural units, with $H\succeq0$ and $K=\mathcal P(H)$, is
\begin{equation}
 \mathcal L=\mathcal C(Y)\ln2+\mathbf d_{\rm obs}\cdot\mathbf f
 -\Tr(GH)-\Tr[Y(F-K)] .
\end{equation}
Put $Y=q\tau$ with $\tau\succeq0$, $\Tr\tau=1$. The identity $\mathcal C(\tau)\ln2=\inf_{T\in\mathcal T}D_{\rm nat}(\tau\Vert T)$ follows by subtracting $D_{\rm nat}(\ZA(\tau)\Vert T)$ from $D_{\rm nat}(\tau\Vert T)$ and approximating $\ZA(\tau)$ by positive definite matrices. Thus the two infima can be taken in either order. Gibbs' variational equality yields
\begin{align}
 &\inf_\tau\{\mathcal C(\tau)\ln2-\Tr[\tau(F-K)]\}\nonumber\\
 &\quad=\inf_{T\in\mathcal T}\inf_\tau
 \{\Tr(\tau\ln\tau)-\Tr[\tau(\ln T+F-K)]\}\nonumber\\
 &\quad=-\ln\sup_{T\in\mathcal T}\Tr\exp(\ln T+F-K).
\end{align}
This last term enters the dual function with the total weight $q$ in both methods.

Slater feasibility survives the port average. The rank argument of Theorem~\ref{thm:rank1} applies to the reduced problem since the slack is $G-\mathcal P(Y)$ and $\Tr\mathcal P(Y)=q$. Hence every optimal source multiplier has rank at most one. The dual function is concave in $H$ and invariant under complex conjugation, so averaging an optimum with its conjugate gives a real optimum.

For PC the dual function is also invariant under conjugating $H$ by either $V$ or $J$. Indeed, $\mathcal P_V(VHV)=\mathcal P_V(H)$, while conjugation by $J$ preserves $F$, $G$, and $\mathcal T$ and commutes with $\mathcal P_V$. The average over this group is still optimal and hence still has rank at most one. It commutes with $V$ and $JV=X_A\otimes\id_B$. If nonzero, it is therefore proportional to a joint $X$-eigenprojector and satisfies $K=H$. Local Pauli $Z$ conjugations permute the four such projectors while preserving $F$ and $\mathcal T$, so the logarithmic term is identical for all four directions. Only the subtracted source cost changes. For $X$ eigenvalues $s_A,s_B=\pm1$ the cost per unit multiplier is
\[
 \bra{s_A s_B}G\ket{s_A s_B}
 =\tfrac14(1+s_Ag_A)(1+s_Bg_B).
\]
Since $g_A,g_B>0$, the minimum occurs at $(-1,-1)$. Thus we may take $P^*=\prj{--}$, invariant under both port permutations.

In either method choose $H^*=h^*P^*$ with $h^*\ge0$, $P^*$ a real rank-one projector, and $\mathcal P(H^*)=H^*$. At $h^*=0$ the direction is immaterial. Strong duality now gives
\begin{equation}
H_*\ln 2 = \mathbf{d}_{\mathrm{obs}}\cdot\mathbf{f}^* - \Tr(G H^*) - q\ln\sup_{T\in\mathcal{T}}\Lambda^*(T),
\label{eq:dual_val}
\end{equation}
where $\Lambda^*(T)=\Tr\exp(\ln T + F^* - H^*)$. Normalize $F^*$ before introducing the barrier. Adding $\beta\id$ to $F^*$ raises $\mathbf d_{\rm obs}\cdot\mathbf f^*$ by $q\beta$ and multiplies $\Lambda^*$ by $e^\beta$, leaving Eq.~\eqref{eq:dual_val} unchanged. Choose the shift so that $\sup_{T\in\mathcal T}\Lambda^*(T)=1$.

Fix any $\eta>0$ and maximize the strictly concave barrier objective $\Lambda_\eta(T)=\Lambda^*(T)+\eta\ln\det T$ over $\mathcal{T}_+=\{T\succ 0:\ZA(T)=T,\ \Tr T=1\}$. Because $\ln\det T\to -\infty$ at $\partial\mathcal{T}_+$, a unique interior maximizer $S_\eta\in\mathcal{T}_+$ exists. The objective is invariant under complex conjugation. Uniqueness therefore makes $S_\eta$ real, as required by Eq.~\eqref{eq:S_param}. First-order stationarity on $\mathcal{T}_+$ gives $D\ln_{S_\eta}[\ZA(R_{0,\eta})] + \eta S_\eta^{-1} = c_\eta\id_4$ for $R_{0,\eta}=\exp(\ln S_\eta+F^*-H^*)$ and scalar $c_\eta=\Lambda^*(S_\eta)+4\eta$. Because the divided-difference operator $D\ln_{S_\eta}$ acts diagonally with strictly positive entries $(\ln\lambda_a-\ln\lambda_b)/(\lambda_a-\lambda_b)>0$ ($1/\lambda_a$ for $\lambda_a=\lambda_b$) in the eigenbasis of $S_\eta$ and maps $S_\eta\mapsto\id_4$ and $\id_4\mapsto S_\eta^{-1}$, inverting $D\ln_{S_\eta}$ gives
\begin{equation}
\ZA(R_{0,\eta}) = c_\eta S_\eta - \eta\id_4 \preceq c_\eta S_\eta.
\end{equation}
Moreover, for every $T\in\mathcal{T}_+$, concavity of $\Lambda^*$ gives $\Lambda^*(T)\le \Lambda^*(S_\eta)+D\Lambda^*_{S_\eta}[T-S_\eta]=c_\eta-\eta\Tr(T S_\eta^{-1})\le c_\eta$, while $c_\eta = \Lambda^*(S_\eta)+4\eta \le \sup_{T\in\mathcal{T}}\Lambda^*(T)+4\eta$. Hence as $\eta\downarrow 0$, $\ln c_\eta \to \ln\sup_{T\in\mathcal{T}}\Lambda^*(T)$.

\emph{Step 3 (Joint limit and saturation).}
First suppose $h^*>0$ and use $h_N=h^*$. For fixed $\eta>0$ the Lie--Trotter product formula~\cite{trotter1959} gives, as $t\downarrow0$,
\begin{align}
R_{t,\eta} &= \Big(S_\eta^{t/2} e^{t F^*/2} e^{-t h^* P^*} e^{t F^*/2} S_\eta^{t/2}\Big)^{1/t} \nonumber\\
&\longrightarrow \exp(\ln S_\eta + F^* - h^* P^*) = R_{0,\eta},
\end{align}
so with $\kappa_{t,\eta}$ chosen minimally subject to Eq.~\eqref{eq:single_round} and $\kappa_{t,\eta}\ge1$, stationarity gives
\begin{align*}
 \lim_{t\downarrow0}\kappa_{t,\eta}
 &=\max\{1,\lambda_{\max}(c_\eta\id_4-\eta S_\eta^{-1})\}\\
 &=\max\{1,c_\eta-\eta/\lambda_{\max}(S_\eta)\}.
\end{align*}
To control the joint limit, set $M_\eta=\|S_\eta^{-1}\|_\infty$ and $b_\eta=1+\ln M_\eta+\|F^*\|_\infty+\|H^*\|_\infty$. Let $U_\eta(t)$ denote the product inside the $1/t$ power. For $|t|b_\eta$ sufficiently small,
\begin{align*}
 t^{-1}\ln U_\eta(t)&=\ln S_\eta+F^*-H^*+E_{t,\eta},\\
 \|E_{t,\eta}\|_\infty&\le C t^2 b_\eta^3 .
\end{align*}
Indeed, after dividing the generators by $b_\eta$ their norms are at most one. The exponential and logarithm series then converge uniformly near $tb_\eta=0$, and $U_\eta(-t)=U_\eta(t)^{-1}$ makes the logarithm odd. This gives the displayed remainder with a constant independent of $\eta$.

Along the stated sequences $tM_\eta\to0$, hence $M_\eta\le1/t$ eventually and $t^2b_\eta^3\to0$. Since $\ln S_\eta\preceq0$, the largest eigenvalues of both exponents are uniformly bounded above. The integral identity for the difference of two matrix exponentials therefore gives $\|R_{t,\eta}-R_{0,\eta}\|_\infty\le C't^2b_\eta^3$. Pinching contracts the operator norm. Conjugating by $S_\eta^{-1/2}$ and using $1\le c_\eta\le1+4\eta$ yields
\[
 0\le\ln\kappa_{t,\eta}\le 4\eta+C'M_\eta t^2b_\eta^3
 \longrightarrow0 .
\]
Such sequences exist, since stationarity gives $M_\eta\le c_\eta/\eta$, so one may take $\eta_N=N^{-1/4}$ and $t_N=N^{-1/2}$.

If $H^*=0$, then $H_*=0$. Indeed, diagonal matrices satisfy the classical constraints with zero objective once the source constraint is dropped. Evaluating the inner infimum on them gives a dual value at most zero, and $\mathcal C\ge0$. We may take $F^*=0$, $S_\eta=\id_4/4$, and $h_N=t_N>0$. Then $R_{t_N,\eta}=S_\eta e^{-h_NP^*}\preceq S_\eta$, so $\kappa_N=1$.

In both cases take $\lambda=1$ in Eq.~\eqref{eq:binom_tail}, put $Q^*=\Tr(GP^*)$, and use the threshold
\[
 z_N=\frac{N\ln[1+Q^*(e^{t_Nh_N}-1)]+\ln(1/\varepsilon_{\rm ph})}
 {t_N h_N}.
\]
Since $h_N$ is bounded and tends to $h^*$, the binomial cumulant expansion gives
\begin{align}
\frac{h_N z_N}{N} &= \frac{\ln[1+Q^*(e^{t_N h_N}-1)]}{t_N} + \frac{\ln(1/\varepsilon_{\mathrm{ph}})}{N t_N} \nonumber\\
&= h_N Q^* + \frac{1}{2}Q^*(1-Q^*)h_N^2 t_N \nonumber\\
&\quad + O(t_N^2) + O\big((N t_N)^{-1}\big) \longrightarrow \Tr(G H^*),
\end{align}
Write $\kappa_N=\kappa_{t_N,\eta_N}$ in the positive-slope case. The count hypothesis gives $T_{\rm sc}^{(N)}/N\to\mathbf d_{\rm obs}\cdot\mathbf f^*$ and $L^{(N)}/N\to q$. In PC only the convergence of $(L-M,M)/N$ to $(q-e_{\rm tot},e_{\rm tot})$ is needed. Since $B_{t_N}=O(1)$ and $\ln\kappa_N\to0$, direct substitution into Eq.~\eqref{eq:H_priv} gives
\begin{align*}
 \lim_{N\to\infty}\frac{H_{\rm priv}}{N}
 &=\frac{\mathbf d_{\rm obs}\cdot\mathbf f^*-\Tr(GH^*)}{\ln2}\\
 &=H_* ,
\end{align*}
where the last equality uses Eq.~\eqref{eq:dual_val} with $\sup_T\Lambda^*(T)=1$.

For the length in Eq.~\eqref{eq:asymp_opt}, the stipulated syndrome cost means $\lambda_{\rm EC}^{(N)}/N\to a=f_{\rm EC}qH(A|B,C,\mathrm{keep})$. On verified blocks the remaining deductions and rounding in Eq.~\eqref{eq:key_length} cost $O(\log N)$ bits since $d_N\le N$. With $0\le H_*\le q$, the normalized length tends to $\min\{q,\max\{0,H_*-a\}\}=R_{\rm Gram}$. An abort due to $\lambda_{\rm EC}^{(N)}\ge L^{(N)}$ on a subsequence is consistent with this limit since then $a\ge q$. The length statement concerns the realized counts used for scoring. An unconditional rate of delivery also requires control of verification failures.

Finally, if $\Lambda^*$ attains its maximum at $S^*\succ0$, take a real maximizer by conjugation and concavity. Stationarity gives $\ZA(R_0)=S^*$. At fixed $S^*$ the same expansion gives $\ln\kappa_N=O(t_N^2)$ for $h^*>0$. For counts $N\mathbf d_{\rm obs}+O(1)$, taking $t_N\propto N^{-1/2}$ makes the threshold correction $O(t_N+(Nt_N)^{-1})=O(N^{-1/2})$. The zero-multiplier choice above gives the same order, proving the asserted shortfall bound.
\end{proof}

\ifcsname ver@hdvips.def\endcsname
  \ExplSyntaxOn
  \cs_new:Npn \IfInArxivUrl #1 { \tl_if_in:nnTF {#1} {arxiv.org/abs/} }
  \ExplSyntaxOff
  \let\biblink\href
  \def\howpubfield{howpublished}
  \renewcommand{\href}[2]{%
    \IfInArxivUrl{#1}{#2\def\pendingarxiv{#1}}{\biblink{#1}{#2}}}
  \def\bibinfo#1#2{%
    \def\thisfield{#1}%
    \ifx\thisfield\howpubfield
      \ifdefined\pendingarxiv
        \biblink{\pendingarxiv}{#2}\let\pendingarxiv\undefined
      \else #2\fi
    \else #2\fi}
\fi
\bibliography{references}

\begin{thebibliography}{50}%
\makeatletter
\providecommand \@ifxundefined [1]{%
 \@ifx{#1\undefined}
}%
\providecommand \@ifnum [1]{%
 \ifnum #1\expandafter \@firstoftwo
 \else \expandafter \@secondoftwo
 \fi
}%
\providecommand \@ifx [1]{%
 \ifx #1\expandafter \@firstoftwo
 \else \expandafter \@secondoftwo
 \fi
}%
\providecommand \natexlab [1]{#1}%
\providecommand \enquote  [1]{``#1''}%
\providecommand \bibnamefont  [1]{#1}%
\providecommand \bibfnamefont [1]{#1}%
\providecommand \citenamefont [1]{#1}%
\providecommand \href@noop [0]{\@secondoftwo}%
\providecommand \href [0]{\begingroup \@sanitize@url \@href}%
\providecommand \@href[1]{\@@startlink{#1}\@@href}%
\providecommand \@@href[1]{\endgroup#1\@@endlink}%
\providecommand \@sanitize@url [0]{\catcode `\\12\catcode `\$12\catcode
  `\&12\catcode `\#12\catcode `\^12\catcode `\_12\catcode `\%12\relax}%
\providecommand \@@startlink[1]{}%
\providecommand \@@endlink[0]{}%
\providecommand \url  [0]{\begingroup\@sanitize@url \@url }%
\providecommand \@url [1]{\endgroup\@href {#1}{\urlprefix }}%
\providecommand \urlprefix  [0]{URL }%
\providecommand \Eprint [0]{\href }%
\providecommand \doibase [0]{https://doi.org/}%
\providecommand \selectlanguage [0]{\@gobble}%
\providecommand \bibinfo  [0]{\@secondoftwo}%
\providecommand \bibfield  [0]{\@secondoftwo}%
\providecommand \translation [1]{[#1]}%
\providecommand \BibitemOpen [0]{}%
\providecommand \bibitemStop [0]{}%
\providecommand \bibitemNoStop [0]{.\EOS\space}%
\providecommand \EOS [0]{\spacefactor3000\relax}%
\providecommand \BibitemShut  [1]{\csname bibitem#1\endcsname}%
\let\auto@bib@innerbib\@empty
\bibitem [{\citenamefont {Bennett}\ and\ \citenamefont
  {Brassard}(1984)}]{bb84}%
  \BibitemOpen
  \bibfield  {author} {\bibinfo {author} {\bibfnamefont {C.~H.}\ \bibnamefont
  {Bennett}}\ and\ \bibinfo {author} {\bibfnamefont {G.}~\bibnamefont
  {Brassard}},\ }\bibfield  {title} {\bibinfo {title} {Quantum cryptography:
  Public key distribution and coin tossing},\ }in\ \href@noop {} {\emph
  {\bibinfo {booktitle} {IEEE International Conference on Computers, Systems,
  and Signal Processing}}}\ (\bibinfo {year} {1984})\ pp.\ \bibinfo {pages}
  {175--179}\BibitemShut {NoStop}%
\bibitem [{\citenamefont {Xu}\ \emph {et~al.}(2020)\citenamefont {Xu},
  \citenamefont {Ma}, \citenamefont {Zhang}, \citenamefont {Lo},\ and\
  \citenamefont {Pan}}]{xu2020}%
  \BibitemOpen
  \bibfield  {author} {\bibinfo {author} {\bibfnamefont {F.}~\bibnamefont
  {Xu}}, \bibinfo {author} {\bibfnamefont {X.}~\bibnamefont {Ma}}, \bibinfo
  {author} {\bibfnamefont {Q.}~\bibnamefont {Zhang}}, \bibinfo {author}
  {\bibfnamefont {H.-K.}\ \bibnamefont {Lo}},\ and\ \bibinfo {author}
  {\bibfnamefont {J.-W.}\ \bibnamefont {Pan}},\ }\bibfield  {title} {\bibinfo
  {title} {Secure quantum key distribution with realistic devices},\
  }\href@noop {} {\bibfield  {journal} {\bibinfo  {journal} {Reviews of Modern
  Physics}\ }\textbf {\bibinfo {volume} {92}},\ \bibinfo {pages} {025002}
  (\bibinfo {year} {2020})}\BibitemShut {NoStop}%
\bibitem [{\citenamefont {Pirandola}\ \emph {et~al.}(2020)\citenamefont
  {Pirandola}, \citenamefont {Andersen}, \citenamefont {Banchi}, \citenamefont
  {Berta}, \citenamefont {Bunandar}, \citenamefont {Colbeck}, \citenamefont
  {Englund}, \citenamefont {Gehring}, \citenamefont {Lupo}, \citenamefont
  {Ottaviani}, \citenamefont {Pereira}, \citenamefont {Razavi}, \citenamefont
  {Shaari}, \citenamefont {Tomamichel}, \citenamefont {Usenko}, \citenamefont
  {Vallone}, \citenamefont {Villoresi},\ and\ \citenamefont
  {Wallden}}]{pirandola2020}%
  \BibitemOpen
  \bibfield  {author} {\bibinfo {author} {\bibfnamefont {S.}~\bibnamefont
  {Pirandola}}, \bibinfo {author} {\bibfnamefont {U.~L.}\ \bibnamefont
  {Andersen}}, \bibinfo {author} {\bibfnamefont {L.}~\bibnamefont {Banchi}},
  \bibinfo {author} {\bibfnamefont {M.}~\bibnamefont {Berta}}, \bibinfo
  {author} {\bibfnamefont {D.}~\bibnamefont {Bunandar}}, \bibinfo {author}
  {\bibfnamefont {R.}~\bibnamefont {Colbeck}}, \bibinfo {author} {\bibfnamefont
  {D.}~\bibnamefont {Englund}}, \bibinfo {author} {\bibfnamefont
  {T.}~\bibnamefont {Gehring}}, \bibinfo {author} {\bibfnamefont
  {C.}~\bibnamefont {Lupo}}, \bibinfo {author} {\bibfnamefont {C.}~\bibnamefont
  {Ottaviani}}, \bibinfo {author} {\bibfnamefont {J.}~\bibnamefont {Pereira}},
  \bibinfo {author} {\bibfnamefont {M.}~\bibnamefont {Razavi}}, \bibinfo
  {author} {\bibfnamefont {J.~S.}\ \bibnamefont {Shaari}}, \bibinfo {author}
  {\bibfnamefont {M.}~\bibnamefont {Tomamichel}}, \bibinfo {author}
  {\bibfnamefont {V.~C.}\ \bibnamefont {Usenko}}, \bibinfo {author}
  {\bibfnamefont {G.}~\bibnamefont {Vallone}}, \bibinfo {author} {\bibfnamefont
  {P.}~\bibnamefont {Villoresi}},\ and\ \bibinfo {author} {\bibfnamefont
  {P.}~\bibnamefont {Wallden}},\ }\bibfield  {title} {\bibinfo {title}
  {Advances in quantum cryptography},\ }\href@noop {} {\bibfield  {journal}
  {\bibinfo  {journal} {Advances in Optics and Photonics}\ }\textbf {\bibinfo
  {volume} {12}},\ \bibinfo {pages} {1012} (\bibinfo {year}
  {2020})}\BibitemShut {NoStop}%
\bibitem [{\citenamefont {Gottesman}\ \emph {et~al.}(2004)\citenamefont
  {Gottesman}, \citenamefont {Lo}, \citenamefont {L\"utkenhaus},\ and\
  \citenamefont {Preskill}}]{gllp}%
  \BibitemOpen
  \bibfield  {author} {\bibinfo {author} {\bibfnamefont {D.}~\bibnamefont
  {Gottesman}}, \bibinfo {author} {\bibfnamefont {H.-K.}\ \bibnamefont {Lo}},
  \bibinfo {author} {\bibfnamefont {N.}~\bibnamefont {L\"utkenhaus}},\ and\
  \bibinfo {author} {\bibfnamefont {J.}~\bibnamefont {Preskill}},\ }\bibfield
  {title} {\bibinfo {title} {Security of quantum key distribution with
  imperfect devices},\ }\href@noop {} {\bibfield  {journal} {\bibinfo
  {journal} {Quantum Inf. Comput.}\ }\textbf {\bibinfo {volume} {4}},\ \bibinfo
  {pages} {325} (\bibinfo {year} {2004})}\BibitemShut {NoStop}%
\bibitem [{\citenamefont {Hwang}(2003)}]{hwang2003}%
  \BibitemOpen
  \bibfield  {author} {\bibinfo {author} {\bibfnamefont {W.-Y.}\ \bibnamefont
  {Hwang}},\ }\bibfield  {title} {\bibinfo {title} {Quantum key distribution
  with high loss: toward global secure communication},\ }\href@noop {}
  {\bibfield  {journal} {\bibinfo  {journal} {Physical Review Letters}\
  }\textbf {\bibinfo {volume} {91}},\ \bibinfo {pages} {057901} (\bibinfo
  {year} {2003})}\BibitemShut {NoStop}%
\bibitem [{\citenamefont {Wang}(2005)}]{wang2005}%
  \BibitemOpen
  \bibfield  {author} {\bibinfo {author} {\bibfnamefont {X.-B.}\ \bibnamefont
  {Wang}},\ }\bibfield  {title} {\bibinfo {title} {Beating the
  photon-number-splitting attack in practical quantum cryptography},\
  }\href@noop {} {\bibfield  {journal} {\bibinfo  {journal} {Physical Review
  Letters}\ }\textbf {\bibinfo {volume} {94}},\ \bibinfo {pages} {230503}
  (\bibinfo {year} {2005})}\BibitemShut {NoStop}%
\bibitem [{\citenamefont {Lo}\ \emph {et~al.}(2005)\citenamefont {Lo},
  \citenamefont {Ma},\ and\ \citenamefont {Chen}}]{lo2005}%
  \BibitemOpen
  \bibfield  {author} {\bibinfo {author} {\bibfnamefont {H.-K.}\ \bibnamefont
  {Lo}}, \bibinfo {author} {\bibfnamefont {X.}~\bibnamefont {Ma}},\ and\
  \bibinfo {author} {\bibfnamefont {K.}~\bibnamefont {Chen}},\ }\bibfield
  {title} {\bibinfo {title} {Decoy state quantum key distribution},\
  }\href@noop {} {\bibfield  {journal} {\bibinfo  {journal} {Physical Review
  Letters}\ }\textbf {\bibinfo {volume} {94}},\ \bibinfo {pages} {230504}
  (\bibinfo {year} {2005})}\BibitemShut {NoStop}%
\bibitem [{\citenamefont {Lo}\ \emph {et~al.}(2012)\citenamefont {Lo},
  \citenamefont {Curty},\ and\ \citenamefont {Qi}}]{mdi2012}%
  \BibitemOpen
  \bibfield  {author} {\bibinfo {author} {\bibfnamefont {H.-K.}\ \bibnamefont
  {Lo}}, \bibinfo {author} {\bibfnamefont {M.}~\bibnamefont {Curty}},\ and\
  \bibinfo {author} {\bibfnamefont {B.}~\bibnamefont {Qi}},\ }\bibfield
  {title} {\bibinfo {title} {Measurement-device-independent quantum key
  distribution},\ }\href@noop {} {\bibfield  {journal} {\bibinfo  {journal}
  {Physical Review Letters}\ }\textbf {\bibinfo {volume} {108}},\ \bibinfo
  {pages} {130503} (\bibinfo {year} {2012})}\BibitemShut {NoStop}%
\bibitem [{\citenamefont {Tamaki}\ \emph {et~al.}(2014)\citenamefont {Tamaki},
  \citenamefont {Curty}, \citenamefont {Kato}, \citenamefont {Lo},\ and\
  \citenamefont {Azuma}}]{tamaki2014}%
  \BibitemOpen
  \bibfield  {author} {\bibinfo {author} {\bibfnamefont {K.}~\bibnamefont
  {Tamaki}}, \bibinfo {author} {\bibfnamefont {M.}~\bibnamefont {Curty}},
  \bibinfo {author} {\bibfnamefont {G.}~\bibnamefont {Kato}}, \bibinfo {author}
  {\bibfnamefont {H.-K.}\ \bibnamefont {Lo}},\ and\ \bibinfo {author}
  {\bibfnamefont {K.}~\bibnamefont {Azuma}},\ }\bibfield  {title} {\bibinfo
  {title} {Loss-tolerant quantum cryptography with imperfect sources},\
  }\href@noop {} {\bibfield  {journal} {\bibinfo  {journal} {Phys. Rev. A}\
  }\textbf {\bibinfo {volume} {90}},\ \bibinfo {pages} {052314} (\bibinfo
  {year} {2014})}\BibitemShut {NoStop}%
\bibitem [{\citenamefont {Wang}\ \emph {et~al.}(2018)\citenamefont {Wang},
  \citenamefont {Tamaki},\ and\ \citenamefont {Curty}}]{wang2018njp}%
  \BibitemOpen
  \bibfield  {author} {\bibinfo {author} {\bibfnamefont {W.}~\bibnamefont
  {Wang}}, \bibinfo {author} {\bibfnamefont {K.}~\bibnamefont {Tamaki}},\ and\
  \bibinfo {author} {\bibfnamefont {M.}~\bibnamefont {Curty}},\ }\bibfield
  {title} {\bibinfo {title} {Finite-key security analysis for quantum key
  distribution with leaky sources},\ }\href@noop {} {\bibfield  {journal}
  {\bibinfo  {journal} {New Journal of Physics}\ }\textbf {\bibinfo {volume}
  {20}},\ \bibinfo {pages} {083027} (\bibinfo {year} {2018})}\BibitemShut
  {NoStop}%
\bibitem [{\citenamefont {Pereira}\ \emph {et~al.}(2019)\citenamefont
  {Pereira}, \citenamefont {Curty},\ and\ \citenamefont
  {Tamaki}}]{pereira2019}%
  \BibitemOpen
  \bibfield  {author} {\bibinfo {author} {\bibfnamefont {M.}~\bibnamefont
  {Pereira}}, \bibinfo {author} {\bibfnamefont {M.}~\bibnamefont {Curty}},\
  and\ \bibinfo {author} {\bibfnamefont {K.}~\bibnamefont {Tamaki}},\
  }\bibfield  {title} {\bibinfo {title} {Quantum key distribution with flawed
  and leaky sources},\ }\href@noop {} {\bibfield  {journal} {\bibinfo
  {journal} {npj Quantum Inf.}\ }\textbf {\bibinfo {volume} {5}},\ \bibinfo
  {pages} {62} (\bibinfo {year} {2019})}\BibitemShut {NoStop}%
\bibitem [{\citenamefont {Wang}\ \emph
  {et~al.}(2019{\natexlab{a}})\citenamefont {Wang}, \citenamefont {Hu},\ and\
  \citenamefont {Yu}}]{scs}%
  \BibitemOpen
  \bibfield  {author} {\bibinfo {author} {\bibfnamefont {X.-B.}\ \bibnamefont
  {Wang}}, \bibinfo {author} {\bibfnamefont {X.-L.}\ \bibnamefont {Hu}},\ and\
  \bibinfo {author} {\bibfnamefont {Z.-W.}\ \bibnamefont {Yu}},\ }\bibfield
  {title} {\bibinfo {title} {Practical long-distance side-channel-free quantum
  key distribution},\ }\href@noop {} {\bibfield  {journal} {\bibinfo  {journal}
  {Physical Review Applied}\ }\textbf {\bibinfo {volume} {12}},\ \bibinfo
  {pages} {054034} (\bibinfo {year} {2019}{\natexlab{a}})}\BibitemShut
  {NoStop}%
\bibitem [{\citenamefont {Zhang}\ \emph {et~al.}(2022)\citenamefont {Zhang},
  \citenamefont {Hu}, \citenamefont {Jiang}, \citenamefont {Chen},
  \citenamefont {Liu}, \citenamefont {Zhang}, \citenamefont {Yu}, \citenamefont
  {Li}, \citenamefont {You}, \citenamefont {Wang}, \citenamefont {Wang},
  \citenamefont {Zhang},\ and\ \citenamefont {Pan}}]{zhang2022prl}%
  \BibitemOpen
  \bibfield  {author} {\bibinfo {author} {\bibfnamefont {C.}~\bibnamefont
  {Zhang}}, \bibinfo {author} {\bibfnamefont {X.-L.}\ \bibnamefont {Hu}},
  \bibinfo {author} {\bibfnamefont {C.}~\bibnamefont {Jiang}}, \bibinfo
  {author} {\bibfnamefont {J.-P.}\ \bibnamefont {Chen}}, \bibinfo {author}
  {\bibfnamefont {Y.}~\bibnamefont {Liu}}, \bibinfo {author} {\bibfnamefont
  {W.}~\bibnamefont {Zhang}}, \bibinfo {author} {\bibfnamefont {Z.-W.}\
  \bibnamefont {Yu}}, \bibinfo {author} {\bibfnamefont {H.}~\bibnamefont {Li}},
  \bibinfo {author} {\bibfnamefont {L.}~\bibnamefont {You}}, \bibinfo {author}
  {\bibfnamefont {Z.}~\bibnamefont {Wang}}, \bibinfo {author} {\bibfnamefont
  {X.-B.}\ \bibnamefont {Wang}}, \bibinfo {author} {\bibfnamefont
  {Q.}~\bibnamefont {Zhang}},\ and\ \bibinfo {author} {\bibfnamefont {J.-W.}\
  \bibnamefont {Pan}},\ }\bibfield  {title} {\bibinfo {title} {Experimental
  side-channel-secure quantum key distribution},\ }\href@noop {} {\bibfield
  {journal} {\bibinfo  {journal} {Physical Review Letters}\ }\textbf {\bibinfo
  {volume} {128}},\ \bibinfo {pages} {190503} (\bibinfo {year}
  {2022})}\BibitemShut {NoStop}%
\bibitem [{\citenamefont {Jiang}\ \emph {et~al.}(2023)\citenamefont {Jiang},
  \citenamefont {Yu}, \citenamefont {Hu},\ and\ \citenamefont
  {Wang}}]{jiang2023}%
  \BibitemOpen
  \bibfield  {author} {\bibinfo {author} {\bibfnamefont {C.}~\bibnamefont
  {Jiang}}, \bibinfo {author} {\bibfnamefont {Z.-W.}\ \bibnamefont {Yu}},
  \bibinfo {author} {\bibfnamefont {X.-L.}\ \bibnamefont {Hu}},\ and\ \bibinfo
  {author} {\bibfnamefont {X.-B.}\ \bibnamefont {Wang}},\ }\bibfield  {title}
  {\bibinfo {title} {Side-channel-secure quantum key distribution with
  imperfect vacuum sources},\ }\href@noop {} {\bibfield  {journal} {\bibinfo
  {journal} {Physical Review Applied}\ }\textbf {\bibinfo {volume} {19}},\
  \bibinfo {pages} {064003} (\bibinfo {year} {2023})}\BibitemShut {NoStop}%
\bibitem [{\citenamefont {Jiang}\ \emph {et~al.}(2024)\citenamefont {Jiang},
  \citenamefont {Hu}, \citenamefont {Yu},\ and\ \citenamefont
  {Wang}}]{jiang2024prr}%
  \BibitemOpen
  \bibfield  {author} {\bibinfo {author} {\bibfnamefont {C.}~\bibnamefont
  {Jiang}}, \bibinfo {author} {\bibfnamefont {X.-L.}\ \bibnamefont {Hu}},
  \bibinfo {author} {\bibfnamefont {Z.-W.}\ \bibnamefont {Yu}},\ and\ \bibinfo
  {author} {\bibfnamefont {X.-B.}\ \bibnamefont {Wang}},\ }\bibfield  {title}
  {\bibinfo {title} {Side-channel security of practical quantum key
  distribution},\ }\href@noop {} {\bibfield  {journal} {\bibinfo  {journal}
  {Physical Review Research}\ }\textbf {\bibinfo {volume} {6}},\ \bibinfo
  {pages} {013266} (\bibinfo {year} {2024})}\BibitemShut {NoStop}%
\bibitem [{\citenamefont {Jiang}\ \emph {et~al.}(2025)\citenamefont {Jiang},
  \citenamefont {Hu}, \citenamefont {Yu}, \citenamefont {Xu},\ and\
  \citenamefont {Wang}}]{jiang2025oe}%
  \BibitemOpen
  \bibfield  {author} {\bibinfo {author} {\bibfnamefont {C.}~\bibnamefont
  {Jiang}}, \bibinfo {author} {\bibfnamefont {X.-L.}\ \bibnamefont {Hu}},
  \bibinfo {author} {\bibfnamefont {Z.-W.}\ \bibnamefont {Yu}}, \bibinfo
  {author} {\bibfnamefont {H.}~\bibnamefont {Xu}},\ and\ \bibinfo {author}
  {\bibfnamefont {X.-B.}\ \bibnamefont {Wang}},\ }\bibfield  {title} {\bibinfo
  {title} {Side-channel-secure quantum key distribution with state-dependent
  correlated errors and {Trojan-horse} attack},\ }\href@noop {} {\bibfield
  {journal} {\bibinfo  {journal} {Optics Express}\ }\textbf {\bibinfo {volume}
  {33}},\ \bibinfo {pages} {51715} (\bibinfo {year} {2025})}\BibitemShut
  {NoStop}%
\bibitem [{\citenamefont {Jiang}\ \emph {et~al.}(2026)\citenamefont {Jiang},
  \citenamefont {Yu},\ and\ \citenamefont {Wang}}]{jiang}%
  \BibitemOpen
  \bibfield  {author} {\bibinfo {author} {\bibfnamefont {C.}~\bibnamefont
  {Jiang}}, \bibinfo {author} {\bibfnamefont {Z.-W.}\ \bibnamefont {Yu}},\ and\
  \bibinfo {author} {\bibfnamefont {X.-B.}\ \bibnamefont {Wang}},\ }\href
  {https://arxiv.org/abs/2607.17465v2} {\bibinfo {title} {The finite key effect
  of side-channel-secure quantum key distribution beyond post-selection
  technique}},\ \bibinfo {howpublished} {arXiv:2607.17465v2} (\bibinfo {year}
  {2026})\BibitemShut {NoStop}%
\bibitem [{\citenamefont {Shan}\ \emph {et~al.}(2026)\citenamefont {Shan},
  \citenamefont {Yin}, \citenamefont {Wang}, \citenamefont {Chen},
  \citenamefont {He}, \citenamefont {Guo},\ and\ \citenamefont {Han}}]{shan}%
  \BibitemOpen
  \bibfield  {author} {\bibinfo {author} {\bibfnamefont {Y.-G.}\ \bibnamefont
  {Shan}}, \bibinfo {author} {\bibfnamefont {Z.-Q.}\ \bibnamefont {Yin}},
  \bibinfo {author} {\bibfnamefont {S.}~\bibnamefont {Wang}}, \bibinfo {author}
  {\bibfnamefont {W.}~\bibnamefont {Chen}}, \bibinfo {author} {\bibfnamefont
  {D.-Y.}\ \bibnamefont {He}}, \bibinfo {author} {\bibfnamefont {G.-C.}\
  \bibnamefont {Guo}},\ and\ \bibinfo {author} {\bibfnamefont {Z.-F.}\
  \bibnamefont {Han}},\ }\bibfield  {title} {\bibinfo {title} {Practical
  phase-coding side-channel-secure quantum key distribution},\ }\href@noop {}
  {\bibfield  {journal} {\bibinfo  {journal} {Science China Information
  Sciences}\ }\textbf {\bibinfo {volume} {69}},\ \bibinfo {pages} {202501}
  (\bibinfo {year} {2026})}\BibitemShut {NoStop}%
\bibitem [{\citenamefont {Kato}(2020)}]{kato2020}%
  \BibitemOpen
  \bibfield  {author} {\bibinfo {author} {\bibfnamefont {G.}~\bibnamefont
  {Kato}},\ }\href@noop {} {\bibinfo {title} {Concentration inequality using
  unconfirmed knowledge}},\ \bibinfo {howpublished} {arXiv:2002.04357}
  (\bibinfo {year} {2020})\BibitemShut {NoStop}%
\bibitem [{\citenamefont {Tomamichel}\ and\ \citenamefont {Renner}(2011)}]{tr}%
  \BibitemOpen
  \bibfield  {author} {\bibinfo {author} {\bibfnamefont {M.}~\bibnamefont
  {Tomamichel}}\ and\ \bibinfo {author} {\bibfnamefont {R.}~\bibnamefont
  {Renner}},\ }\bibfield  {title} {\bibinfo {title} {Uncertainty relation for
  smooth entropies},\ }\href@noop {} {\bibfield  {journal} {\bibinfo  {journal}
  {Phys. Rev. Lett.}\ }\textbf {\bibinfo {volume} {106}},\ \bibinfo {pages}
  {110506} (\bibinfo {year} {2011})}\BibitemShut {NoStop}%
\bibitem [{\citenamefont {Tomamichel}\ \emph {et~al.}(2012)\citenamefont
  {Tomamichel}, \citenamefont {Lim}, \citenamefont {Gisin},\ and\ \citenamefont
  {Renner}}]{tomamichel2012}%
  \BibitemOpen
  \bibfield  {author} {\bibinfo {author} {\bibfnamefont {M.}~\bibnamefont
  {Tomamichel}}, \bibinfo {author} {\bibfnamefont {C.~C.~W.}\ \bibnamefont
  {Lim}}, \bibinfo {author} {\bibfnamefont {N.}~\bibnamefont {Gisin}},\ and\
  \bibinfo {author} {\bibfnamefont {R.}~\bibnamefont {Renner}},\ }\bibfield
  {title} {\bibinfo {title} {Tight finite-key analysis for quantum
  cryptography},\ }\href@noop {} {\bibfield  {journal} {\bibinfo  {journal}
  {Nat. Commun.}\ }\textbf {\bibinfo {volume} {3}},\ \bibinfo {pages} {634}
  (\bibinfo {year} {2012})}\BibitemShut {NoStop}%
\bibitem [{\citenamefont {Tomamichel}\ \emph {et~al.}(2011)\citenamefont
  {Tomamichel}, \citenamefont {Schaffner}, \citenamefont {Smith},\ and\
  \citenamefont {Renner}}]{lh}%
  \BibitemOpen
  \bibfield  {author} {\bibinfo {author} {\bibfnamefont {M.}~\bibnamefont
  {Tomamichel}}, \bibinfo {author} {\bibfnamefont {C.}~\bibnamefont
  {Schaffner}}, \bibinfo {author} {\bibfnamefont {A.}~\bibnamefont {Smith}},\
  and\ \bibinfo {author} {\bibfnamefont {R.}~\bibnamefont {Renner}},\
  }\bibfield  {title} {\bibinfo {title} {Leftover hashing against quantum side
  information},\ }\href@noop {} {\bibfield  {journal} {\bibinfo  {journal}
  {IEEE Trans. Inf. Theory}\ }\textbf {\bibinfo {volume} {57}},\ \bibinfo
  {pages} {5524} (\bibinfo {year} {2011})}\BibitemShut {NoStop}%
\bibitem [{\citenamefont {Tupkary}\ \emph {et~al.}(2024)\citenamefont
  {Tupkary}, \citenamefont {Tan},\ and\ \citenamefont {L\"utkenhaus}}]{vl}%
  \BibitemOpen
  \bibfield  {author} {\bibinfo {author} {\bibfnamefont {D.}~\bibnamefont
  {Tupkary}}, \bibinfo {author} {\bibfnamefont {E.~Y.-Z.}\ \bibnamefont
  {Tan}},\ and\ \bibinfo {author} {\bibfnamefont {N.}~\bibnamefont
  {L\"utkenhaus}},\ }\bibfield  {title} {\bibinfo {title} {Security proof for
  variable-length quantum key distribution},\ }\href@noop {} {\bibfield
  {journal} {\bibinfo  {journal} {Phys. Rev. Res.}\ }\textbf {\bibinfo {volume}
  {6}},\ \bibinfo {pages} {023002} (\bibinfo {year} {2024})}\BibitemShut
  {NoStop}%
\bibitem [{\citenamefont {Ogawa}\ and\ \citenamefont
  {Hayashi}(2004)}]{ogawa2004}%
  \BibitemOpen
  \bibfield  {author} {\bibinfo {author} {\bibfnamefont {T.}~\bibnamefont
  {Ogawa}}\ and\ \bibinfo {author} {\bibfnamefont {M.}~\bibnamefont
  {Hayashi}},\ }\bibfield  {title} {\bibinfo {title} {On error exponents in
  quantum hypothesis testing},\ }\href@noop {} {\bibfield  {journal} {\bibinfo
  {journal} {IEEE Trans. Inf. Theory}\ }\textbf {\bibinfo {volume} {50}},\
  \bibinfo {pages} {1368} (\bibinfo {year} {2004})}\BibitemShut {NoStop}%
\bibitem [{\citenamefont {Hayashi}(2002)}]{hayashi2002}%
  \BibitemOpen
  \bibfield  {author} {\bibinfo {author} {\bibfnamefont {M.}~\bibnamefont
  {Hayashi}},\ }\bibfield  {title} {\bibinfo {title} {Optimal sequence of
  quantum measurements in the sense of {Stein's} lemma in quantum hypothesis
  testing},\ }\href@noop {} {\bibfield  {journal} {\bibinfo  {journal} {J.
  Phys. A: Math. Gen.}\ }\textbf {\bibinfo {volume} {35}},\ \bibinfo {pages}
  {10759} (\bibinfo {year} {2002})}\BibitemShut {NoStop}%
\bibitem [{\citenamefont {Christandl}\ \emph {et~al.}(2009)\citenamefont
  {Christandl}, \citenamefont {K\"onig},\ and\ \citenamefont
  {Renner}}]{christandl2009}%
  \BibitemOpen
  \bibfield  {author} {\bibinfo {author} {\bibfnamefont {M.}~\bibnamefont
  {Christandl}}, \bibinfo {author} {\bibfnamefont {R.}~\bibnamefont
  {K\"onig}},\ and\ \bibinfo {author} {\bibfnamefont {R.}~\bibnamefont
  {Renner}},\ }\bibfield  {title} {\bibinfo {title} {Postselection technique
  for quantum channels with applications to quantum cryptography},\ }\href@noop
  {} {\bibfield  {journal} {\bibinfo  {journal} {Phys. Rev. Lett.}\ }\textbf
  {\bibinfo {volume} {102}},\ \bibinfo {pages} {020504} (\bibinfo {year}
  {2009})}\BibitemShut {NoStop}%
\bibitem [{\citenamefont {Shan}\ \emph {et~al.}(2025)\citenamefont {Shan},
  \citenamefont {Yin}, \citenamefont {Wang}, \citenamefont {Chen},
  \citenamefont {He}, \citenamefont {Guo},\ and\ \citenamefont
  {Han}}]{shan2025}%
  \BibitemOpen
  \bibfield  {author} {\bibinfo {author} {\bibfnamefont {Y.-G.}\ \bibnamefont
  {Shan}}, \bibinfo {author} {\bibfnamefont {Z.-Q.}\ \bibnamefont {Yin}},
  \bibinfo {author} {\bibfnamefont {S.}~\bibnamefont {Wang}}, \bibinfo {author}
  {\bibfnamefont {W.}~\bibnamefont {Chen}}, \bibinfo {author} {\bibfnamefont
  {D.-Y.}\ \bibnamefont {He}}, \bibinfo {author} {\bibfnamefont {G.-C.}\
  \bibnamefont {Guo}},\ and\ \bibinfo {author} {\bibfnamefont {Z.-F.}\
  \bibnamefont {Han}},\ }\bibfield  {title} {\bibinfo {title} {Improved
  finite-key analysis for side-channel-secure quantum key distribution with de
  {Finetti} reduction},\ }\href@noop {} {\bibfield  {journal} {\bibinfo
  {journal} {Phys. Scr.}\ }\textbf {\bibinfo {volume} {100}},\ \bibinfo {pages}
  {115117} (\bibinfo {year} {2025})}\BibitemShut {NoStop}%
\bibitem [{\citenamefont {Hirschman}(1952)}]{hirschman1952}%
  \BibitemOpen
  \bibfield  {author} {\bibinfo {author} {\bibfnamefont {I.~I.}\ \bibnamefont
  {Hirschman}, \bibfnamefont {Jr.}},\ }\bibfield  {title} {\bibinfo {title} {A
  convexity theorem for certain groups of transformations},\ }\href@noop {}
  {\bibfield  {journal} {\bibinfo  {journal} {J. Anal. Math.}\ }\textbf
  {\bibinfo {volume} {2}},\ \bibinfo {pages} {209} (\bibinfo {year}
  {1952})}\BibitemShut {NoStop}%
\bibitem [{\citenamefont {Sutter}\ \emph {et~al.}(2017)\citenamefont {Sutter},
  \citenamefont {Berta},\ and\ \citenamefont {Tomamichel}}]{sutter2017}%
  \BibitemOpen
  \bibfield  {author} {\bibinfo {author} {\bibfnamefont {D.}~\bibnamefont
  {Sutter}}, \bibinfo {author} {\bibfnamefont {M.}~\bibnamefont {Berta}},\ and\
  \bibinfo {author} {\bibfnamefont {M.}~\bibnamefont {Tomamichel}},\ }\bibfield
   {title} {\bibinfo {title} {Multivariate trace inequalities},\ }\href@noop {}
  {\bibfield  {journal} {\bibinfo  {journal} {Commun. Math. Phys.}\ }\textbf
  {\bibinfo {volume} {352}},\ \bibinfo {pages} {37} (\bibinfo {year}
  {2017})}\BibitemShut {NoStop}%
\bibitem [{\citenamefont {Regula}\ and\ \citenamefont {Tomamichel}(2026)}]{rt}%
  \BibitemOpen
  \bibfield  {author} {\bibinfo {author} {\bibfnamefont {B.}~\bibnamefont
  {Regula}}\ and\ \bibinfo {author} {\bibfnamefont {M.}~\bibnamefont
  {Tomamichel}},\ }\href@noop {} {\bibinfo {title} {Rethinking quantum smooth
  entropies: Tight one-shot analysis of quantum privacy amplification}},\
  \bibinfo {howpublished} {arXiv:2603.04493} (\bibinfo {year}
  {2026})\BibitemShut {NoStop}%
\bibitem [{\citenamefont {Tan}\ \emph {et~al.}(2026)\citenamefont {Tan},
  \citenamefont {Regula},\ and\ \citenamefont {Tomamichel}}]{trt}%
  \BibitemOpen
  \bibfield  {author} {\bibinfo {author} {\bibfnamefont {M.~S.}\ \bibnamefont
  {Tan}}, \bibinfo {author} {\bibfnamefont {B.}~\bibnamefont {Regula}},\ and\
  \bibinfo {author} {\bibfnamefont {M.}~\bibnamefont {Tomamichel}},\
  }\href@noop {} {\bibinfo {title} {Making the most of leftovers: Improved
  privacy amplification for quantum key distribution}},\ \bibinfo
  {howpublished} {arXiv:2609.38306} (\bibinfo {year} {2026})\BibitemShut
  {NoStop}%
\bibitem [{\citenamefont {Winick}\ \emph {et~al.}(2018)\citenamefont {Winick},
  \citenamefont {L\"utkenhaus},\ and\ \citenamefont {Coles}}]{winick2018}%
  \BibitemOpen
  \bibfield  {author} {\bibinfo {author} {\bibfnamefont {A.}~\bibnamefont
  {Winick}}, \bibinfo {author} {\bibfnamefont {N.}~\bibnamefont
  {L\"utkenhaus}},\ and\ \bibinfo {author} {\bibfnamefont {P.~J.}\ \bibnamefont
  {Coles}},\ }\bibfield  {title} {\bibinfo {title} {Reliable numerical key
  rates for quantum key distribution},\ }\href@noop {} {\bibfield  {journal}
  {\bibinfo  {journal} {Quantum}\ }\textbf {\bibinfo {volume} {2}},\ \bibinfo
  {pages} {77} (\bibinfo {year} {2018})}\BibitemShut {NoStop}%
\bibitem [{\citenamefont {Primaatmaja}\ \emph {et~al.}(2019)\citenamefont
  {Primaatmaja}, \citenamefont {Lavie}, \citenamefont {Goh}, \citenamefont
  {Wang},\ and\ \citenamefont {Lim}}]{primaatmaja2019}%
  \BibitemOpen
  \bibfield  {author} {\bibinfo {author} {\bibfnamefont {I.~W.}\ \bibnamefont
  {Primaatmaja}}, \bibinfo {author} {\bibfnamefont {E.}~\bibnamefont {Lavie}},
  \bibinfo {author} {\bibfnamefont {K.~T.}\ \bibnamefont {Goh}}, \bibinfo
  {author} {\bibfnamefont {C.}~\bibnamefont {Wang}},\ and\ \bibinfo {author}
  {\bibfnamefont {C.~C.~W.}\ \bibnamefont {Lim}},\ }\bibfield  {title}
  {\bibinfo {title} {Versatile security analysis of
  measurement-device-independent quantum key distribution},\ }\href@noop {}
  {\bibfield  {journal} {\bibinfo  {journal} {Phys. Rev. A}\ }\textbf {\bibinfo
  {volume} {99}},\ \bibinfo {pages} {062332} (\bibinfo {year}
  {2019})}\BibitemShut {NoStop}%
\bibitem [{\citenamefont {Wang}\ \emph
  {et~al.}(2019{\natexlab{b}})\citenamefont {Wang}, \citenamefont
  {Primaatmaja}, \citenamefont {Lavie}, \citenamefont {Varvitsiotis},\ and\
  \citenamefont {Lim}}]{wang2019npj}%
  \BibitemOpen
  \bibfield  {author} {\bibinfo {author} {\bibfnamefont {Y.}~\bibnamefont
  {Wang}}, \bibinfo {author} {\bibfnamefont {I.~W.}\ \bibnamefont
  {Primaatmaja}}, \bibinfo {author} {\bibfnamefont {E.}~\bibnamefont {Lavie}},
  \bibinfo {author} {\bibfnamefont {A.}~\bibnamefont {Varvitsiotis}},\ and\
  \bibinfo {author} {\bibfnamefont {C.~C.~W.}\ \bibnamefont {Lim}},\ }\bibfield
   {title} {\bibinfo {title} {Characterising the correlations of
  prepare-and-measure quantum networks},\ }\href@noop {} {\bibfield  {journal}
  {\bibinfo  {journal} {npj Quantum Inf.}\ }\textbf {\bibinfo {volume} {5}},\
  \bibinfo {pages} {17} (\bibinfo {year} {2019}{\natexlab{b}})}\BibitemShut
  {NoStop}%
\bibitem [{\citenamefont {Tomamichel}\ \emph {et~al.}(2009)\citenamefont
  {Tomamichel}, \citenamefont {Colbeck},\ and\ \citenamefont
  {Renner}}]{tcr2009}%
  \BibitemOpen
  \bibfield  {author} {\bibinfo {author} {\bibfnamefont {M.}~\bibnamefont
  {Tomamichel}}, \bibinfo {author} {\bibfnamefont {R.}~\bibnamefont
  {Colbeck}},\ and\ \bibinfo {author} {\bibfnamefont {R.}~\bibnamefont
  {Renner}},\ }\bibfield  {title} {\bibinfo {title} {A fully quantum asymptotic
  equipartition property},\ }\href@noop {} {\bibfield  {journal} {\bibinfo
  {journal} {IEEE Trans. Inf. Theory}\ }\textbf {\bibinfo {volume} {55}},\
  \bibinfo {pages} {5840} (\bibinfo {year} {2009})}\BibitemShut {NoStop}%
\bibitem [{\citenamefont {Tomamichel}(2016)}]{tomamichel2016}%
  \BibitemOpen
  \bibfield  {author} {\bibinfo {author} {\bibfnamefont {M.}~\bibnamefont
  {Tomamichel}},\ }\href@noop {} {\emph {\bibinfo {title} {Quantum Information
  Processing with Finite Resources: Mathematical Foundations}}},\ \bibinfo
  {series} {SpringerBriefs in Mathematical Physics}, Vol.~\bibinfo {volume}
  {5}\ (\bibinfo  {publisher} {Springer},\ \bibinfo {year} {2016})\BibitemShut
  {NoStop}%
\bibitem [{\citenamefont {Fan}(1949)}]{kyfan1949}%
  \BibitemOpen
  \bibfield  {author} {\bibinfo {author} {\bibfnamefont {K.}~\bibnamefont
  {Fan}},\ }\bibfield  {title} {\bibinfo {title} {On a theorem of {Weyl}
  concerning eigenvalues of linear transformations. {I}},\ }\href@noop {}
  {\bibfield  {journal} {\bibinfo  {journal} {Proc. Natl. Acad. Sci. U.S.A.}\
  }\textbf {\bibinfo {volume} {35}},\ \bibinfo {pages} {652} (\bibinfo {year}
  {1949})}\BibitemShut {NoStop}%
\bibitem [{\citenamefont {Lieb}(1973)}]{lieb1973}%
  \BibitemOpen
  \bibfield  {author} {\bibinfo {author} {\bibfnamefont {E.~H.}\ \bibnamefont
  {Lieb}},\ }\bibfield  {title} {\bibinfo {title} {Convex trace functions and
  the {Wigner--Yanase--Dyson} conjecture},\ }\href@noop {} {\bibfield
  {journal} {\bibinfo  {journal} {Adv. Math.}\ }\textbf {\bibinfo {volume}
  {11}},\ \bibinfo {pages} {267} (\bibinfo {year} {1973})}\BibitemShut
  {NoStop}%
\bibitem [{\citenamefont {Tropp}(2012)}]{tropp2012}%
  \BibitemOpen
  \bibfield  {author} {\bibinfo {author} {\bibfnamefont {J.~A.}\ \bibnamefont
  {Tropp}},\ }\bibfield  {title} {\bibinfo {title} {From joint convexity of
  quantum relative entropy to a concavity theorem of {Lieb}},\ }\href@noop {}
  {\bibfield  {journal} {\bibinfo  {journal} {Proc. Am. Math. Soc.}\ }\textbf
  {\bibinfo {volume} {140}},\ \bibinfo {pages} {1757} (\bibinfo {year}
  {2012})}\BibitemShut {NoStop}%
\bibitem [{\citenamefont {Krawczyk}(1994)}]{krawczyk1994}%
  \BibitemOpen
  \bibfield  {author} {\bibinfo {author} {\bibfnamefont {H.}~\bibnamefont
  {Krawczyk}},\ }\bibfield  {title} {\bibinfo {title} {{LFSR}-based hashing and
  authentication},\ }in\ \href@noop {} {\emph {\bibinfo {booktitle} {Advances
  in Cryptology --- CRYPTO '94}}},\ \bibinfo {series} {Lecture Notes in
  Computer Science}, Vol.\ \bibinfo {volume} {839}\ (\bibinfo  {publisher}
  {Springer},\ \bibinfo {year} {1994})\ pp.\ \bibinfo {pages}
  {129--139}\BibitemShut {NoStop}%
\bibitem [{\citenamefont {Molina}\ and\ \citenamefont {Watrous}(2012)}]{mw}%
  \BibitemOpen
  \bibfield  {author} {\bibinfo {author} {\bibfnamefont {A.}~\bibnamefont
  {Molina}}\ and\ \bibinfo {author} {\bibfnamefont {J.}~\bibnamefont
  {Watrous}},\ }\bibfield  {title} {\bibinfo {title} {Hedging bets with
  correlated quantum strategies},\ }\href@noop {} {\bibfield  {journal}
  {\bibinfo  {journal} {Proc. R. Soc. A}\ }\textbf {\bibinfo {volume} {468}},\
  \bibinfo {pages} {2614} (\bibinfo {year} {2012})}\BibitemShut {NoStop}%
\bibitem [{\citenamefont {Zhou}\ \emph {et~al.}(2022)\citenamefont {Zhou},
  \citenamefont {Sasaki},\ and\ \citenamefont {Koashi}}]{zsk}%
  \BibitemOpen
  \bibfield  {author} {\bibinfo {author} {\bibfnamefont {H.}~\bibnamefont
  {Zhou}}, \bibinfo {author} {\bibfnamefont {T.}~\bibnamefont {Sasaki}},\ and\
  \bibinfo {author} {\bibfnamefont {M.}~\bibnamefont {Koashi}},\ }\bibfield
  {title} {\bibinfo {title} {Numerical method for finite-size security analysis
  of quantum key distribution},\ }\href@noop {} {\bibfield  {journal} {\bibinfo
   {journal} {Phys. Rev. Res.}\ }\textbf {\bibinfo {volume} {4}},\ \bibinfo
  {pages} {033126} (\bibinfo {year} {2022})}\BibitemShut {NoStop}%
\bibitem [{\citenamefont {Arqand}\ and\ \citenamefont {Tan}(2026)}]{at}%
  \BibitemOpen
  \bibfield  {author} {\bibinfo {author} {\bibfnamefont {A.}~\bibnamefont
  {Arqand}}\ and\ \bibinfo {author} {\bibfnamefont {E.~Y.-Z.}\ \bibnamefont
  {Tan}},\ }\bibfield  {title} {\bibinfo {title} {Marginal-constrained entropy
  accumulation theorem},\ }\href@noop {} {\bibfield  {journal} {\bibinfo
  {journal} {Quantum}\ }\textbf {\bibinfo {volume} {10}},\ \bibinfo {pages}
  {2273} (\bibinfo {year} {2026})}\BibitemShut {NoStop}%
\bibitem [{\citenamefont {Koashi}(2009)}]{koashi2009}%
  \BibitemOpen
  \bibfield  {author} {\bibinfo {author} {\bibfnamefont {M.}~\bibnamefont
  {Koashi}},\ }\bibfield  {title} {\bibinfo {title} {Simple security proof of
  quantum key distribution based on complementarity},\ }\href@noop {}
  {\bibfield  {journal} {\bibinfo  {journal} {New J. Phys.}\ }\textbf {\bibinfo
  {volume} {11}},\ \bibinfo {pages} {045018} (\bibinfo {year}
  {2009})}\BibitemShut {NoStop}%
\bibitem [{\citenamefont {Hayashi}\ and\ \citenamefont
  {Tsurumaru}(2012)}]{hayashi2012}%
  \BibitemOpen
  \bibfield  {author} {\bibinfo {author} {\bibfnamefont {M.}~\bibnamefont
  {Hayashi}}\ and\ \bibinfo {author} {\bibfnamefont {T.}~\bibnamefont
  {Tsurumaru}},\ }\bibfield  {title} {\bibinfo {title} {Concise and tight
  security analysis of the {Bennett--Brassard} 1984 protocol with finite key
  lengths},\ }\href@noop {} {\bibfield  {journal} {\bibinfo  {journal} {New J.
  Phys.}\ }\textbf {\bibinfo {volume} {14}},\ \bibinfo {pages} {093014}
  (\bibinfo {year} {2012})}\BibitemShut {NoStop}%
\bibitem [{\citenamefont {Tsurumaru}(2020)}]{tsurumaru2020}%
  \BibitemOpen
  \bibfield  {author} {\bibinfo {author} {\bibfnamefont {T.}~\bibnamefont
  {Tsurumaru}},\ }\bibfield  {title} {\bibinfo {title} {Leftover hashing from
  quantum error correction: Unifying the two approaches to the security proof
  of quantum key distribution},\ }\href@noop {} {\bibfield  {journal} {\bibinfo
   {journal} {IEEE Trans. Inf. Theory}\ }\textbf {\bibinfo {volume} {66}},\
  \bibinfo {pages} {3465} (\bibinfo {year} {2020})}\BibitemShut {NoStop}%
\bibitem [{\citenamefont {Lieb}\ and\ \citenamefont
  {Ruskai}(1973)}]{liebruskai1973}%
  \BibitemOpen
  \bibfield  {author} {\bibinfo {author} {\bibfnamefont {E.~H.}\ \bibnamefont
  {Lieb}}\ and\ \bibinfo {author} {\bibfnamefont {M.~B.}\ \bibnamefont
  {Ruskai}},\ }\bibfield  {title} {\bibinfo {title} {Proof of the strong
  subadditivity of quantum-mechanical entropy},\ }\href@noop {} {\bibfield
  {journal} {\bibinfo  {journal} {J. Math. Phys.}\ }\textbf {\bibinfo {volume}
  {14}},\ \bibinfo {pages} {1938} (\bibinfo {year} {1973})}\BibitemShut
  {NoStop}%
\bibitem [{\citenamefont {Lindblad}(1974)}]{lindblad1974}%
  \BibitemOpen
  \bibfield  {author} {\bibinfo {author} {\bibfnamefont {G.}~\bibnamefont
  {Lindblad}},\ }\bibfield  {title} {\bibinfo {title} {Expectations and entropy
  inequalities for finite quantum systems},\ }\href@noop {} {\bibfield
  {journal} {\bibinfo  {journal} {Commun. Math. Phys.}\ }\textbf {\bibinfo
  {volume} {39}},\ \bibinfo {pages} {111} (\bibinfo {year} {1974})}\BibitemShut
  {NoStop}%
\bibitem [{\citenamefont {Devetak}\ and\ \citenamefont
  {Winter}(2005)}]{devetak2005}%
  \BibitemOpen
  \bibfield  {author} {\bibinfo {author} {\bibfnamefont {I.}~\bibnamefont
  {Devetak}}\ and\ \bibinfo {author} {\bibfnamefont {A.}~\bibnamefont
  {Winter}},\ }\bibfield  {title} {\bibinfo {title} {Distillation of secret key
  and entanglement from quantum states},\ }\href@noop {} {\bibfield  {journal}
  {\bibinfo  {journal} {Proc. R. Soc. A}\ }\textbf {\bibinfo {volume} {461}},\
  \bibinfo {pages} {207} (\bibinfo {year} {2005})}\BibitemShut {NoStop}%
\bibitem [{\citenamefont {Trotter}(1959)}]{trotter1959}%
  \BibitemOpen
  \bibfield  {author} {\bibinfo {author} {\bibfnamefont {H.~F.}\ \bibnamefont
  {Trotter}},\ }\bibfield  {title} {\bibinfo {title} {On the product of
  semi-groups of operators},\ }\href@noop {} {\bibfield  {journal} {\bibinfo
  {journal} {Proc. Am. Math. Soc.}\ }\textbf {\bibinfo {volume} {10}},\
  \bibinfo {pages} {545} (\bibinfo {year} {1959})}\BibitemShut {NoStop}%
\end{thebibliography}%

\end{document}